\documentclass[longauth]{aa}  

\usepackage{graphicx}
\AtBeginDocument{\setlength{\abovecaptionskip}{4pt}}

\usepackage{txfonts}
\usepackage{lipsum}
\usepackage{subcaption}         %
\usepackage{lscape}             %
\usepackage{placeins}           %

\begin{document}
\nolinenumbers
\let\linenumbers\relax

   \title{Flash spectroscopy of three Type~II-P supernovae: pre-supernova mass loss from partially stripped progenitors}

   \titlerunning{Flash spectroscopy and plateau light curves}

   \author{Zi-Yang Wang\inst{1,2}
           \and Ning-Chen Sun\inst{1,2,3}\corrauth{sunnc@ucas.ac.cn (SNC)}
           \and Qiang Xi\inst{1,2}
           \and Ying-Zhen Cui\inst{2}
           \and Samaporn Tinyanont\inst{4}
           \and David Aguado\inst{5,6}
           \and Ismael Pérez-Fournon\inst{5,6}
           \and Frédérick Poidevin\inst{5,6}
           \and Ryan J. Foley\inst{7}
           \and Kishore C. Patra\inst{7}
           \and César Rojas-Bravo\inst{1,2}
           \and Junjie Jin\inst{2}
           \and Yiming Mao\inst{2,1}
           \and Beichuan Wang\inst{2,1}
           \and Yu Zhang\inst{2}
           \and Justyn Maund\inst{8}
           \and Klaas Wiersema\inst{9}
           \and Kanthanakorn Noysena\inst{4}
           \and Krittapas Chanchaiworawit\inst{4}
           \and Chun Chen\inst{10,11,12}
           \and Bin Ma\inst{10,11}
           \and Lingzhi Wang\inst{13,14}
           \and Giuliano Pignata\inst{15}
           \and Li-Xin Yu\inst{16}
           \and Xiaohan Chen\inst{1,2}
           \and Ze-Hui Peng\inst{17}
           \and Anyu Wang\inst{1,2}
           \and Jie-Wei Zhao\inst{18,19}
           \and Duo-Le Cao\inst{10,11}
           \and Ping Chen\inst{20,21}
           \and Zhong-Nan Dong\inst{2}
           \and Zhen Guo\inst{22,14}
           \and Min He\inst{2}
           \and Wei-Sen Huang\inst{10,11,23}
           \and Jin-Ji Li\inst{10,11}
           \and Wenxiong Li\inst{2}
           \and Xia Li\inst{10,11}
           \and Jia-Qi Lin\inst{10,11}
           \and Pu Lin\inst{10,11}
           \and David López Fernández-Nespral\inst{5,6}
           \and Alicia López-Oramas\inst{5,6}
           \and Zexi Niu\inst{1,2}
           \and Yanan Wang\inst{2}
           \and Fang-Yu Xu\inst{23}
           \and Hao-Nan Yang\inst{10,11}
           \and Yan Yu\inst{10,11,2}
           \and Xiang-Tao Zeng\inst{10,11}
           \and Hao-Ran Zhang\inst{10,11}
           \and Yi-Nan Zhu\inst{2}
           \and Hong Wu\inst{2,1}
           \and Jifeng Liu\inst{2,1,3}
   }

   \institute{
      School of Astronomy and Space Science, University of Chinese Academy of Sciences, Beijing 100049, China
      \and National Astronomical Observatories, Chinese Academy of Sciences, Beijing 100101, China
      \and Institute for Frontiers in Astronomy and Astrophysics, Beijing Normal University, Beijing 102206, China
      \and National Astronomical Research Institute of Thailand (Public Organization), 260 Moo 4, Donkaew, Maerim, Chiang Mai 50180, Thailand
      \and Instituto de Astrofísica de Canarias, Vía Láctea, 38205, La Laguna, Tenerife, Spain
      \and Universidad de La Laguna, Departamento de Astrofísica, 38206, La Laguna, Tenerife, Spain
      \and Department of Astronomy and Astrophysics, University of California, Santa Cruz, CA 95064, USA
      \and Department of Physics, Royal Holloway, University of London, Egham TW20 0EX, United Kingdom
      \and Centre for Astrophysics Research, University of Hertfordshire, Hatfield AL10 9AB, UK
      \and School of Physics and Astronomy, Sun Yat-sen University, Zhuhai 519082, China
      \and CSST Science Center for the Guangdong-Hong Kong-Macau Greater Bay Area, Sun Yat-sen University, Zhuhai 519082, China
      \and Dipartimento di Fisica, Università di Napoli ``Federico II'', Compl. Univ. di Monte S. Angelo, Via Cinthia, I-80126, Napoli, Italy
      \and College of Science, Hainan Tropical Ocean University, Sanya, 572022, China
      \and Chinese Academy of Sciences South America Center for Astronomy (CASSACA), National Astronomical Observatories, CAS, Beijing 100101, China
      \and Instituto de Alta Investigación, Universidad de Tarapacá, Casilla 7D, Arica, Chile
      \and School of Marine Science and Technology, Hainan Tropical Ocean University, Sanya, 572022, China
      \and School of Physics and Astronomy, Beijing Normal University, Beijing 100875, China
      \and South-Western Institute for Astronomy Research, Yunnan University, Kunming 650500, People's Republic of China
      \and Yunnan Key Laboratory of Survey Science, Yunnan University, Kunming, Yunnan 650500, People's Republic of China
      \and Institute for Advanced Study in Physics, Zhejiang University, Hangzhou 310058, China
      \and Institute for Astronomy, School of Physics, Zhejiang University, Hangzhou 310058, China
      \and Instituto de Física y Astronomía, Universidad de Valparaíso, ave. Gran Bretaña, 1111, Casilla 5030, Valparaíso, Chile
      \and Yunnan Observatories, Chinese Academy of Sciences, Kunming 650011, China
   }

   \date{}

\abstract
{How envelope stripping affects mass loss shortly before core collapse remains uncertain. Early flash-ionisation lines in Type~II supernovae (SNe) trace recently lost material, whereas the plateau light curve probes the hydrogen-rich envelope retained at explosion.}
{We investigate the immediate circumstellar environments of SNe~2025mvn, 2025ngs, and 2025pjx and estimate how much hydrogen-rich material remained in the progenitors of the two events with well-sampled short plateaus.}
{We use time-series spectra to measure the flash durations from He~\textsc{ii} $\lambda4686$ and compare the early line profiles with \textsc{cmfgen} models. For SNe~2025ngs and 2025pjx, both observed through the plateau-to-tail transition, we fit the bolometric light curves with hydrodynamical models.}
{The rest-frame flash durations are $2.94\pm0.88$, $7.45\pm1.75$, and $3.63\pm0.93$~d for SNe~2025mvn, 2025ngs, and 2025pjx, respectively. 
In the preferred compact models, the mass of circumstellar material within a few $10^{14}$~cm of the progenitors is of order $10^{-2}\,M_\odot$.
At a wind speed of $50~{\rm km\,s^{-1}}$, the flash durations imply mass-loss rates of order $10^{-2}\,M_\odot\,{\rm yr}^{-1}$. SNe~2025ngs and 2025pjx were relatively luminous and began their transitions from the plateau to the radioactive tail about 63 and 74~d after explosion, respectively. Their light curves favour retained hydrogen-rich envelope masses of $3.3$ and $4.9\,M_\odot$, respectively. The transition was not observed in SN~2025mvn, so its plateau duration is only a lower limit.}
{The short plateaus of SNe~2025ngs and 2025pjx favour partial envelope stripping. The best-fitting single-star models adopt wind mass-loss rates about three times those of the unscaled Dutch prescription, making ordinary winds alone an unlikely explanation. A companion may have stripped part of the hydrogen envelope earlier in the progenitor's evolution. For the mass loss traced by the flash spectra, however, we favour a trigger within the star over ongoing binary mass transfer: either energy deposition by waves excited during late nuclear burning or pulsational instability of the hydrogen envelope.}


   \maketitle

\section{Introduction}
\label{sec:Introduction}
Mass loss links the late evolution of a massive star to its core-collapse supernova (SN). Most hydrogen-rich Type~II SNe (SNe~II), particularly Type~IIP events, arise from red-supergiant (RSG) progenitors that retain a substantial H-rich envelope until explosion \citep[e.g.][]{Smartt2015PASA...32...16S,Davies2018MNRAS.474.2116D, Niu2023SN2023ixf,Hong2024SN2024ggi}. Mass loss occurs throughout stellar evolution, with RSG winds and binary interaction affecting the final H-envelope mass and structure \citep[e.g.][]{Smith2014ARA&A..52..487S, Meynet2015A&A...575A..60M,Zapartas2019HydrogenRich,Zapartas2021CoreMasses,Niu2026SN2018gj}. Shortly before core collapse, some progenitors experience mass loss at rates substantially higher than those of ordinary RSG winds, producing dense circumstellar material (CSM). Possible mechanisms include enhanced winds, eruptive mass ejection associated with late-stage nuclear burning, and binary interaction \citep[e.g.][]{Quataert2012MNRAS.423L..92Q, Quataert2016MNRAS.458.1214Q,Fuller2017MNRAS.470.1642F}.

Long-term mass loss can affect the plateau duration of Type~IIP SNe by changing the H-rich envelope retained at explosion. The optical plateau is shaped by hydrogen recombination in the expanding ejecta. Its duration depends primarily on the mass of the hydrogen-rich envelope and the explosion energy, and is also affected by $^{56}$Ni heating and mixing \citep{Popov1993ApJ...414..712P,Eastman1994ApJ...430..300E,Kasen2009ApJ...703.2205K,Goldberg2019ApJ...879....3G}. Plateau slopes and optically thick-phase durations show continuous distributions, without a clear separation between SNe~IIP and SNe~IIL \citep{Anderson2014ApJ...786...67A,GonzalezGaitan2015MNRAS.451.2212G,Valenti2016MNRAS.459.3939V,Gutierrez2017ApJ...850...89G,Faran2018MNRAS.473..513F}. Rare plateaus lasting 50--70 days may reveal partially stripped RSGs: several luminous examples imply H-envelope masses of a few solar masses and occupy the transition towards SNe~IIb \citep{Hiramatsu2021ApJ...913...55H}. SN~2023ufx and candidate IIb--short-plateau events further extend this sequence \citep{Tucker2024ApJ...976..178T,Ravi2025ApJ...982...12R,Farah2025arXiv250912470F}. A short plateau does not, however, uniquely determine the envelope mass: modelling of SN~2020jfo has yielded substantially different ejecta-mass estimates \citep{SinghTeja2022ApJ...930...34S,Ailawadhi2023MNRAS.519..248A}. Light-curve fits are also degenerate in radius, ejecta mass, and energy, and similar final envelope structures can arise from different zero-age main-sequence masses \citep{Goldberg2019ApJ...879....3G,Dessart2019A&A...625A...9D}. Dense CSM introduces a further degeneracy by altering the early rise and photospheric luminosity \citep{Morozova2017ApJ...838...28M,Forster2018NatAs...2..808F,Dessart2023A&A...677A.105D}. Independent constraints are therefore required to translate a short plateau into progenitor parameters.

Pre-supernova mass loss can be probed through flash spectroscopy of the CSM immediately outside the progenitor. Early SN radiation, including that from shock breakout and ejecta--CSM interaction, photoionises this material, producing transient narrow H and He emission lines, high-ionisation CNO lines, and often electron-scattering wings \citep{Chevalier1994ApJ...420..268C,Dessart2024arXiv240504259D}. The early spectrum of the Type~IIb SN~2013cu revealed a highly ionised circumstellar wind \citep{Gal-Yam2014Natur.509..471G}. Such spectra probe the ionised CSM and do not necessarily identify the progenitor's spectral type before explosion \citep{Groh2014A&A...572L..11G,Grafener2016MNRAS.455..112G}. SN~2013fs showed that ordinary SNe~IIP can also be surrounded by dense CSM within $\lesssim10^{15}$~cm \citep{Yaron2017NatPh..13..510Y,Dessart2017A&A...605A..83D,Bullivant2018MNRAS.476.1497B}. These signatures are common but short-lived: they were detected in at least 18\% of SNe~II observed within five days of explosion \citep{Khazov2016ApJ...818....3K}, while a ZTF sample with spectra obtained within two days yielded a lower limit of 36\% at 95\% confidence \citep{Bruch2023ApJ...952..119B}. Multi-epoch flash spectra, interpreted with radiative-transfer models, constrain the CSM ionisation, density, composition, and radial extent, and provide estimates of the pre-SN mass-loss rate \citep{Boian2020MNRAS.496.1325B,Dessart2023A&A...677A.105D}. Radiation-hydrodynamical and non-LTE calculations also relate the duration of electron-scattering-broadened line profiles to CSM density and mass-loss rate \citep{JacobsonGalan2024ApJ...970..189J}. These inferences remain conditional on the adopted wind velocity, density law, geometry, and explosion model, and are therefore most informative when combined with constraints from the later SN evolution.

The flash phase and plateau provide complementary probes of recent mass loss and the H-rich envelope retained at explosion. Although these diagnostics probe different stages of the mass-loss history, the underlying processes may be linked through the progenitor structure. The mechanisms responsible for enhanced pre-SN mass loss remain uncertain. In wave-driven scenarios, energy transport from late-stage nuclear burning to the envelope depends on the stellar structure \citep{Quataert2012MNRAS.423L..92Q,Shiode2014ApJ...780...96S,Fuller2017MNRAS.470.1642F,Wu2021ApJ...906....3W}, while the envelope response depends on its binding energy, convective structure, and the rate and duration of energy deposition \citep{Dessart2010MNRAS.405.2113D,Ouchi2019ApJ...877..141O,Leung2020ApJ...903...66L,Tsang2022ApJ...936...28T}. Earlier mass loss can modify this structure and the response to wave heating \citep{Fuller2018MNRAS.476.1853F,Wu2022ApJ...930..119W}, raising the question of whether the mass of the remaining H-rich envelope influences pre-SN mass loss. Short-plateau SNe~II can arise from partially stripped RSGs \citep{HydroMorozova2015,Hiramatsu2021ApJ...913...55H}; those with flash-ionisation features therefore offer an opportunity to investigate recent mass loss from such progenitors. Comparing CSM properties inferred from flash spectra with envelope constraints from the light curve can help explore this possible connection, without assuming that the same mass-loss episode produced both the compact CSM and the reduced envelope. An extended RSG atmosphere or chromosphere also remains an alternative explanation for nearby dense material \citep{Dessart2017A&A...605A..83D,FullerTsuna2024OJAp}.

We present a homogeneous photometric and spectroscopic study of SNe~2025mvn, 2025ngs, and 2025pjx, three Type~IIP SNe showing early flash-ionisation features. We determine their explosion epochs and light-curve parameters, place them within the broader Type~IIP population, and compare their flash-feature evolution with public \textsc{cmfgen} sequences to infer model-dependent CSM properties. Hydrodynamical light-curve modelling of SNe~2025pjx and 2025ngs provides complementary constraints on their retained H-rich envelopes and explosion properties. Together, these analyses allow us to explore the possible connection between recent mass loss and envelope stripping. Section~\ref{sec:Basic sample information} introduces the sample, and Sections~\ref{sec:Photometry} and \ref{sec:Spectroscopy} present the photometric and spectroscopic analyses, respectively. The subsequent sections discuss the implications for pre-SN mass loss and H-envelope stripping and summarise our conclusions.

\section{Basic sample information}
\label{sec:sample}
\label{sec:Basic sample information}
\label{subsec:Individual Objects}

\begin{figure*}[!tp]
\centering
\includegraphics[width=0.79\linewidth]{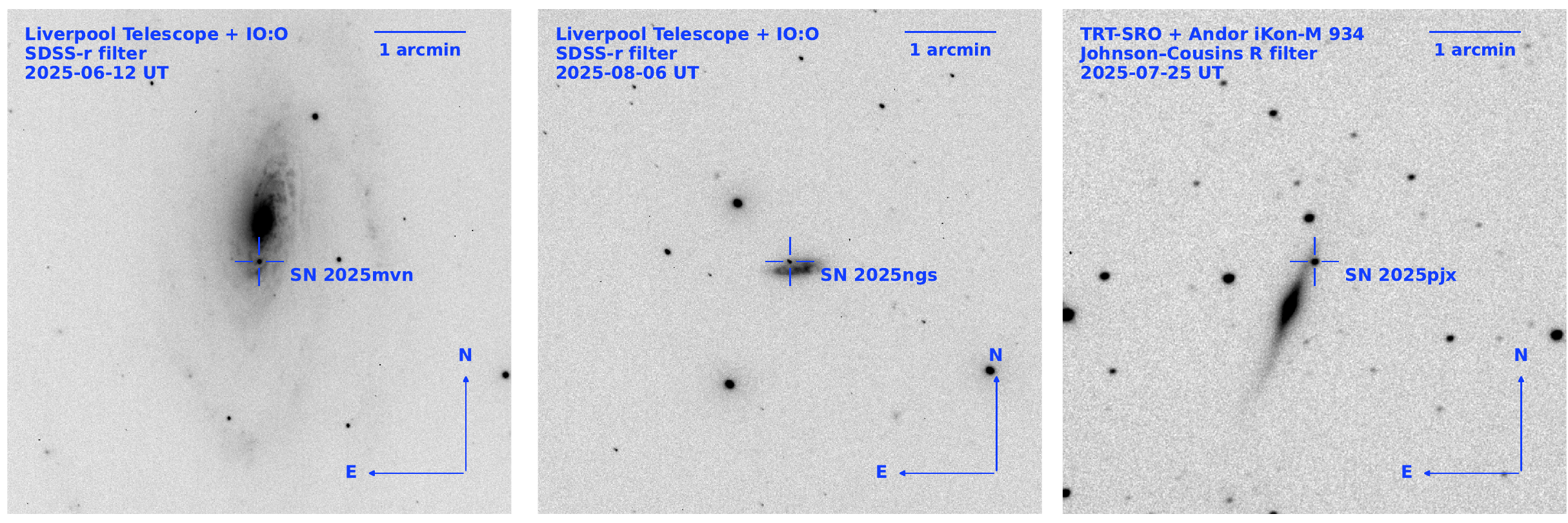}
\caption{Finding charts for SNe~2025mvn and 2025ngs (LT/IO:O, Sloan $r$, 12 June and 6 August 2025, respectively) and SN~2025pjx (TRT-SRO/Andor iKon-M 934, Johnson--Cousins $R$, 25 July 2025). Blue crosshairs mark the SNe; blue bars span $1^\prime$. Each field is $5.5^\prime\times5.5^\prime$, north up and east to the left.}
\label{fig:finding_chart}
\end{figure*}

\subsection{SN 2025mvn}
\label{subsubsec:SN 2025mvn}

SN\,2025mvn (also designated ATLAS25fwv, GOTO25dhi, ZTF25aaugeio, PS25esv, and WFST260106bppuj) was discovered by the Asteroid Terrestrial-impact Last Alert System \citep[ATLAS;][]{Tonry2018PASP..130f4505T,Smith2020PASP..132h5002S,Shingles2021TNSAN...7....1S} on 2025 June 3.32 UT (MJD = 60829.32), at an orange-band magnitude of $o=17.91$~mag \citep{Tonry2025TNSTR2081....1T}. All dates in this paper are given in UT. The last reliable ATLAS $o$-band non-detection was obtained at MJD = 60827.31, with a limiting magnitude of $o>20.32$~mag. A spectrum obtained 0.94~d after discovery led to its classification as a Type II SN \citep{Andrews2025TNSCR2099....1A}.

SN\,2025mvn is located at RA = $13^\mathrm{h}13^\mathrm{m}27\fs855$ and Dec = $+36\degr35\arcmin11\farcs65$, approximately 26\farcs41 south and 4\farcs58 east of the centre of its host galaxy, NGC\,5033 (Fig.~\ref{fig:finding_chart}). All coordinates in this paper are given in J2000. According to the NASA/IPAC Extragalactic Database (NED), the host has a heliocentric recessional velocity of $v=873\pm1$~km~s$^{-1}$, corresponding to a spectroscopic redshift $z=0.002912$ \citep{Springob2005ApJS..160..149S}. We retain this redshift for all rest-frame wavelength and phase corrections. Because the low recession velocity makes a flow-model distance \citep{Mould2000ApJ...529..786M} sensitive to peculiar motions, we instead adopt the redshift-independent Cosmicflows-4 baryonic Tully--Fisher distance $D=19.5\pm4.4$~Mpc \citep{Kourkchi2022MNRAS.511.6160K}, corresponding to a distance modulus $\mu=31.45\pm0.49$~mag.

The Milky Way reddening towards SN\,2025mvn is $E(B-V)_{\rm MW}=0.01$~mag \citep{Schlafly2011ApJ...737..103S}. The early spectra show strong host-galaxy Na\,I\,D absorption, with a total equivalent width of $ {\rm EW}({\rm Na\,I\,D})_{\rm host}=4.53\pm0.05$~\AA. Using the empirical relation discussed by \citet{Turatto2003fthp.conf..200T} gives a nominal estimate of $A_{V,\rm host}\approx2.21\pm0.02$~mag. However, saturation and the scatter in the Na\,I\,D--reddening relation make this estimate unreliable at such a large equivalent width. We therefore adopt $A_{V,\rm host}=3.41\pm0.29$~mag from the colour evolution, as described in Section~\ref{subsec:colour_evolution}. Adding the Galactic foreground contribution gives a total line-of-sight extinction of $A_V=A_{V,\rm MW}+A_{V,\rm host}=3.44\pm0.29$~mag.

\subsection{SN 2025ngs}
\label{subsubsec:SN 2025ngs}

SN\,2025ngs (also designated ATLAS25gbi, ZTF25aauvber, PS25dmt, and GOTO24kef) was discovered with the ACAM1 camera on the ATLAS Haleakala telescope on 2025 June 12.40 (MJD = 60838.40), at an orange-band magnitude of $o=18.20$~mag \citep[AB;][]{Tonry2025TNSTR2188....1T}. ATLAS also obtained a prediscovery detection on 2025 June 11.39 (MJD = 60837.39), at $o=18.75\pm0.26$~mag.\footnote{\url{https://fallingstar-data.com/}} The last non-detection was obtained by the Zwicky Transient Facility \citep[ZTF;][]{Bellm2019PASP..131a8002B} on 2025 June 11.26 (MJD = 60837.26), with an $r$-band limiting magnitude of 19.84~mag.\footnote{\url{https://lasair-ztf.lsst.ac.uk/objects/ZTF25aauvber}} SN\,2025ngs was classified as a Type II SN from a spectrum obtained the day after discovery \citep{Angus2025TNSCR2209....1A}.

SN\,2025ngs is located at RA = $15^\mathrm{h}35^\mathrm{m}16\fs677$ and Dec = $+30\degr51\arcmin55\farcs75$, approximately 4\farcs74 north and 4\farcs58 east of the centre of its host galaxy, NGC\,5961 (Fig.~\ref{fig:finding_chart}). We adopt the spectroscopic redshift $z=0.0063$ reported in the TNS classification for the rest-frame wavelength and phase corrections \citep{Angus2025TNSCR2209....1A}. For this host, we adopt the distance corrected for Virgo infall alone, as the Great Attractor and the Shapley Supercluster have a relatively small effect on the inferred distance. The corrected velocity is $v_{\rm flow}=2197\pm28$~km~s$^{-1}$, calculated following \citet{Mould2000ApJ...529..786M}. This gives a Hubble-flow distance of $d_H=30.1\pm2.1$~Mpc and a distance modulus of $\mu_H=32.39\pm0.15$~mag. Our adopted distance is consistent with the distance of 31.8~Mpc estimated for the NGC\,5961 group by \citet{Karachentsev2017AstBu..72..111K}.

The Milky Way reddening towards SN\,2025ngs is $E(B-V)_{\rm MW}=0.025$~mag \citep{Schlafly2011ApJ...737..103S}. Its first spectrum shows narrow Na\,I\,D absorption associated with the host galaxy. We fitted the doublet with Gaussian profiles within a Markov chain Monte Carlo (MCMC) framework, obtaining a total equivalent width of $ {\rm EW}({\rm Na\,I\,D})=0.882\pm0.108$~\AA. The empirical relation of \citet{Poznanski2012MNRAS.426.1465P} gives $E(B-V)_{\rm host}=0.152\pm0.045$~mag. Adding the Galactic contribution gives $E(B-V)_{\rm tot}=0.177\pm0.045$~mag.\footnote{For SN\,2025ngs and SN\,2025pjx, the quoted Na\,I\,D-based reddening uncertainties are propagated from the equivalent-width measurements and do not include the intrinsic scatter of the empirical relation.}

\subsection{SN 2025pjx}
\label{subsubsec:SN 2025pjx}

SN\,2025pjx (also designated GOTO25ene, ATLAS25gua, PS25fbw, and ZTF25abbgiu) was first detected by the Gravitational-wave Optical Transient Observer \citep[GOTO;][]{Steeghs2022MNRAS.511.2405S,Dyer2022SPIE12182E..1YD,Dyer2024SPIE13094E..1XD} on 2025 June 30.17 (MJD = 60856.17), at an \textit{L-GOTO} magnitude of 19.19~mag \citep[AB;][]{Kumar2025TNSTR2489....1K}. The discovery report gives a preceding same-filter non-detection on 2025 June 29.18 (MJD = 60855.18), with a limiting magnitude of 19.4~mag. A later ASAS-SN $g$-band non-detection at MJD = 60855.60 had a limiting magnitude of 18.8~mag.\footnote{\url{https://asas-sn.osu.edu/photometry}} We use the same-filter GOTO observations to bracket the explosion epoch. SN\,2025pjx was classified as a Type II SN from a spectrum obtained 2.4~d after discovery \citep{Tucker2025TNSCR2528....1T}.

SN\,2025pjx is located at RA = $00^\mathrm{h}53^\mathrm{m}25\fs413$ and Dec = $+29\degr16\arcmin42\farcs44$, approximately 29\farcs18 north and 16\farcs45 west of the centre of its host galaxy, UGC\,00542 (Fig.~\ref{fig:finding_chart}). Given the relatively high recession velocity of UGC\,00542, peculiar motions have a smaller fractional effect on its inferred distance. We therefore adopt a Hubble-flow distance corrected for infall towards Virgo and the Great Attractor. The additional Shapley Supercluster correction has little effect on the inferred distance. With $v_{\rm flow}=4445\pm21$~km~s$^{-1}$ \citep{Mould2000ApJ...529..786M}, we infer a Hubble-flow distance of $d_H=60.9\pm4.3$~Mpc and a distance modulus of $\mu_H=33.92\pm0.15$~mag.\footnote{We adopt $H_0=73$~km~s$^{-1}$~Mpc$^{-1}$.} The adopted velocity corresponds to a flow-corrected redshift of $z_{\rm flow}=0.0148\pm0.0001$, rather than a heliocentric spectroscopic redshift.

The Milky Way reddening towards SN\,2025pjx is $E(B-V)_{\rm MW}=0.05$~mag \citep{Schlafly2011ApJ...737..103S}. Its first spectrum shows narrow host-galaxy Na\,I\,D absorption. Using the same Gaussian-profile MCMC procedure as for SN\,2025ngs, we measured a total equivalent width of $ {\rm EW}({\rm Na\,I\,D})=0.556\pm0.029$~\AA. Applying the relation of \citet{Poznanski2012MNRAS.426.1465P} gives $E(B-V)_{\rm host}=0.063\pm0.005$~mag and a total line-of-sight reddening of $E(B-V)_{\rm tot}=0.113\pm0.005$~mag.

\section{Photometry}
\label{sec:Photometry}
\subsection{Photometric evolution}
\label{subsec:Photometric evolution}

\begin{figure}[!t]
    \centering
    \includegraphics[width=0.95\linewidth]{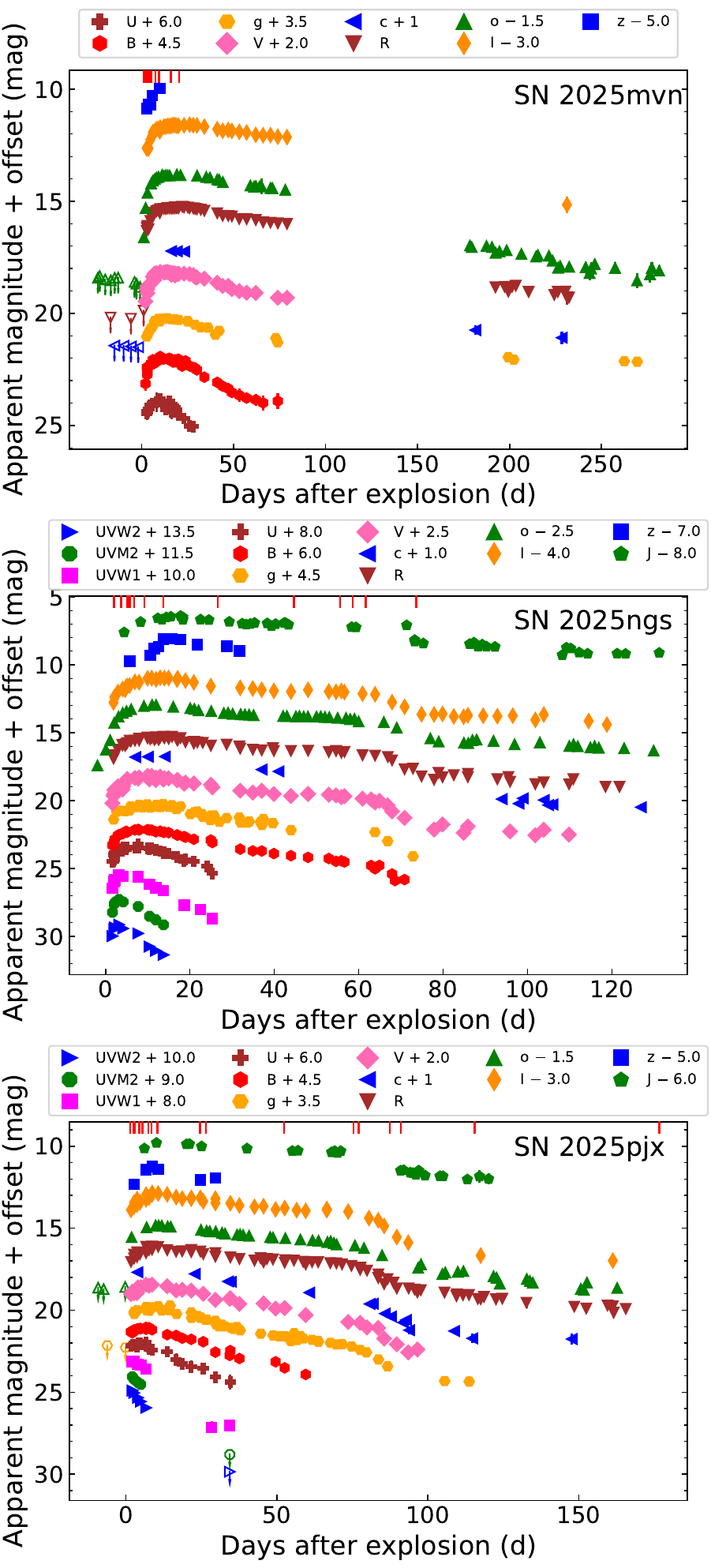}
\caption{Multiband light curves of SNe~2025mvn, 2025ngs, and 2025pjx (top to bottom) relative to explosion. Red ticks mark spectra; open symbols with arrows indicate upper limits. Legends give the magnitude offsets. Most uncertainties are smaller than the symbols.}
\label{fig:lc}
\end{figure}

\begin{figure}
    \centering
    \includegraphics[width=1\linewidth]{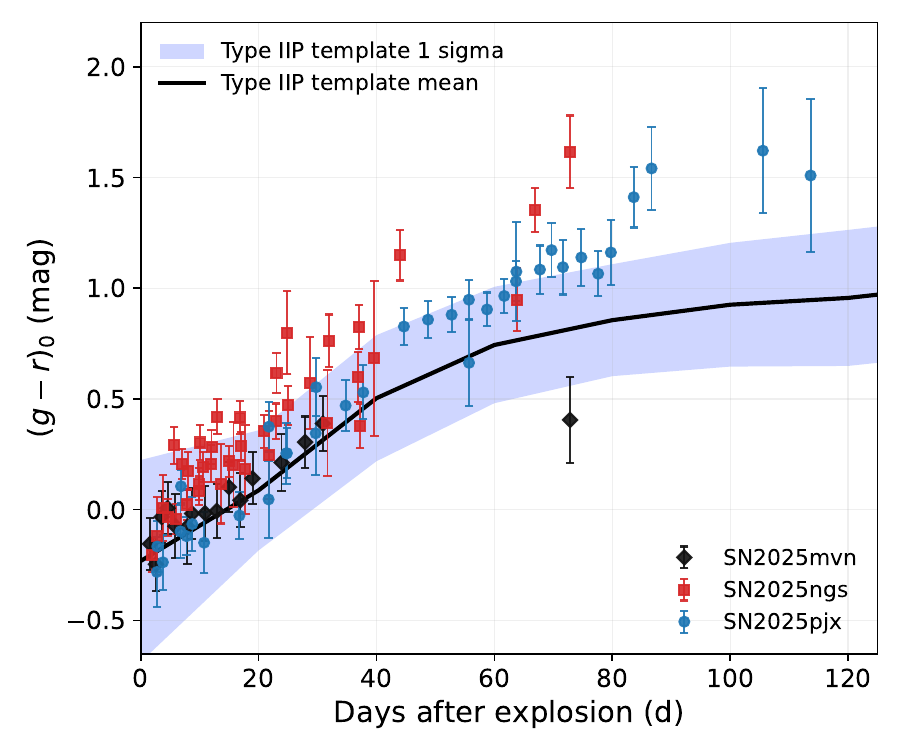}
    \caption{Colour evolution of SN~2025mvn, SN~2025ngs, and SN~2025pjx compared with the Type IIP colour template of \citet{Das2025PASP..137d4203D}. The black curve and blue shaded region represent the mean template and its $1\sigma$ dispersion, respectively. The photometry of the three SNe has been corrected for Galactic and host-galaxy extinction.}
\label{fig:color}
\end{figure}

We obtained optical and near-infrared photometry with TRT-SRO, the Liverpool Telescope (LT), REM, Xinglong-35cm, and the Sun Yat-sen University (SYSU) 80~cm Infrared Telescope. We supplemented these observations with photometry from ATLAS, ZTF, ASAS-SN, and \textit{Swift}/UVOT. Figure~\ref{fig:lc} shows the multiband apparent light curves of SNe~2025mvn, 2025ngs, and 2025pjx. The blue bands decline more rapidly after maximum, while the redder bands show a slowly evolving plateau. A seasonal gap leaves the plateau-to-tail transition of SN~2025mvn unobserved, whereas SN~2025ngs and SN~2025pjx were observed through the decline towards the late-time tail. Details of the observations and data reduction are given in Appendix~\ref{app:observations_data_reduction}. The photometry is listed in Appendix~\ref{app:photometric_measurements}; the full machine-readable table will be available at the CDS.

We estimated the explosion epochs of SN~2025mvn and SN~2025ngs by fitting their early ATLAS $o$-band fluxes with an empirical power-law model \citep[e.g.][]{GonzalezGaitan2015MNRAS.451.2212G,Firth2015MNRAS.446.3895F}, fixing the index to two:
\begin{equation}
    F(t)=B+A\left[\max\left(t-t_{\rm exp},0\right)\right]^2,
    \label{eq:early_rise}
\end{equation}
where $B$ is the pre-explosion background flux, $A$ is a normalization constant, and $t_{\rm exp}$ is the adopted explosion epoch. Including the ATLAS forced-photometry flux uncertainties, we obtain explosion epochs of $\mathrm{MJD}~60828.14\pm0.30$ for SN~2025mvn and $\mathrm{MJD}~60837.30\pm0.20$ for SN~2025ngs. For SN~2025pjx, the first two ATLAS $o$-band detections were nearly five days apart, whereas the last \textit{L-GOTO} non-detection ($\mathrm{MJD}~60855.18$) preceded the first detection in the same filter ($\mathrm{MJD}~60856.17$) by less than a day. We therefore adopt the midpoint of the \textit{L-GOTO} interval, $t_{\rm exp}=\mathrm{MJD}~60855.67\pm0.49$, with half the interval as the uncertainty. These explosion epochs are used throughout the analysis.

We measured the optical peak magnitudes and epochs using weighted second-order polynomial fits to the $R/r$-band detections near maximum \citep[e.g.][]{Hosseinzadeh2017ApJ...836..158H,Li2014arXiv1407.3506L}. Uncertainties were estimated using Monte Carlo realizations over several fitting windows, with an additional systematic uncertainty of $0.10$~mag included in quadrature for the peak magnitudes (Appendix~\ref{app:optical_peak_measurements}). SN~2025mvn reaches $m_{R,\mathrm{peak}}=15.3\pm0.1$~mag at $\mathrm{MJD}_{\mathrm{peak}}=60849.6^{+0.9}_{-1.6}$; its broad, nearly flat-topped maximum accounts for the relatively large uncertainty in the peak epoch. For SN~2025ngs, we obtain $m_{R/r,\mathrm{peak}}=15.5\pm0.1$~mag at $\mathrm{MJD}_{\mathrm{peak}}=60850.8^{+0.8}_{-0.4}$. For SN~2025pjx, the transformed $R$-band light curve reaches $m_{R,\mathrm{peak}}=16.2\pm0.1$~mag at $\mathrm{MJD}_{\mathrm{peak}}=60867.9^{+1.4}_{-0.9}$. These peak measurements are used consistently in Figs.~\ref{fig:lc_comparison} and \ref{fig:lc_parameter_space}.

\begin{figure*}[!tp]
    \centering
    \includegraphics[width=0.795\linewidth]
    {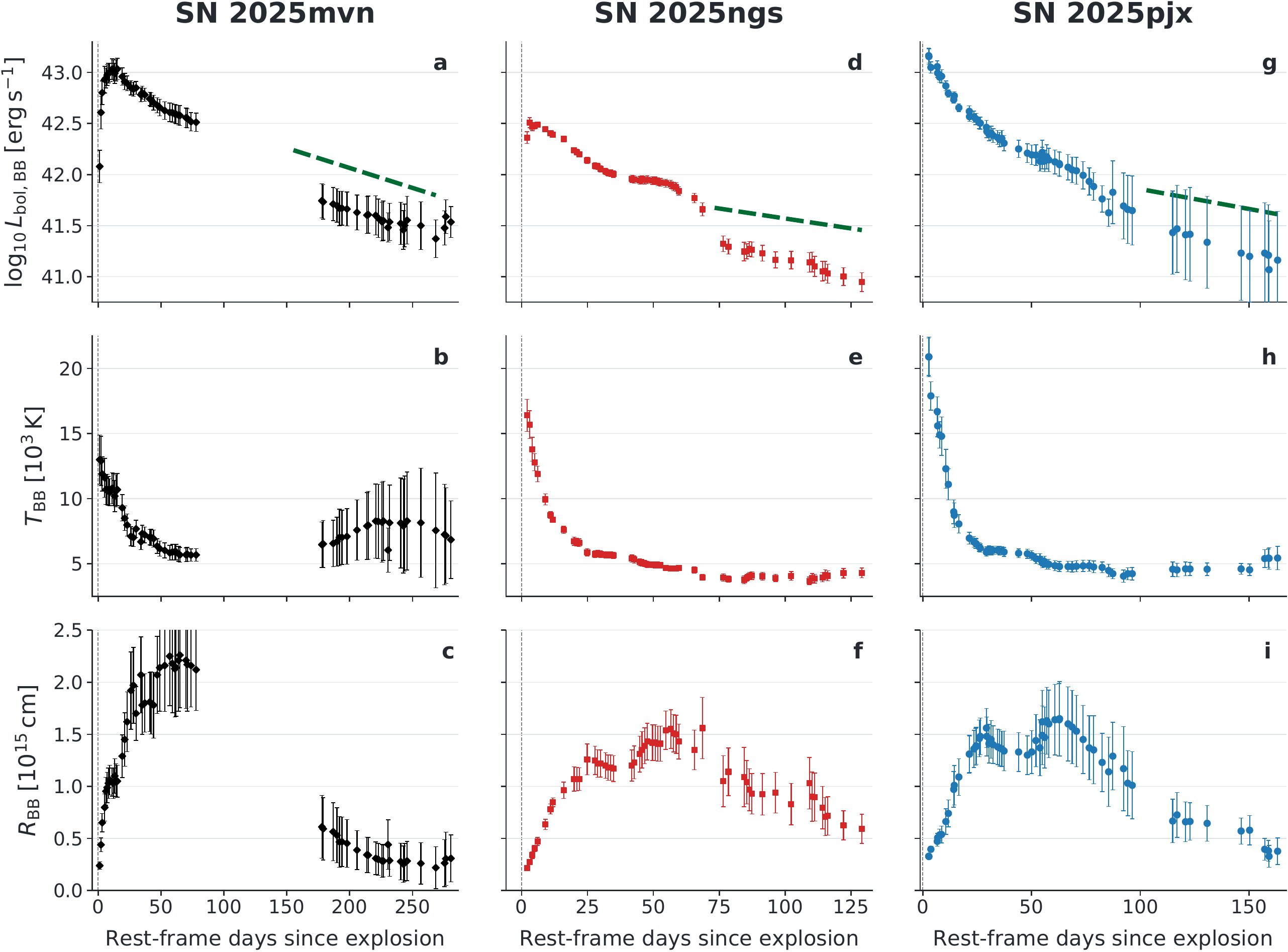}
\caption{Blackbody-corrected bolometric luminosity, temperature, and radius (top to bottom) of SNe~2025mvn, 2025ngs, and 2025pjx (left to right). Rest-frame phases are relative to explosion (vertical dashed lines). We omit the first three SN~2025ngs epochs, which rely on constant-colour extrapolation. Error bars show only statistical photometric and blackbody-fit uncertainties from \textsc{SuperBol}. Dark green dashed lines show fully trapped $^{56}$Co decay normalised to the tail and shifted upwards by 0.4~dex for display.}
    \label{fig:three_sn_bb_evolution}
\end{figure*}
\subsection{Colour evolution}
\label{subsec:colour_evolution}

Figure~\ref{fig:color} compares the Galactic- and host-extinction-corrected $(g-r)_0$ colour curves of SN~2025mvn, SN~2025ngs, and SN~2025pjx with the Type IIP template of \citet{Das2025PASP..137d4203D}. For SN~2025mvn, matching its Galactic-extinction-corrected colour curve to the template gives the adopted $A_{V,\rm host}=3.41\pm0.29$~mag, corresponding to $E(g-r)_{\rm host}=1.20\pm0.10$~mag for $R_V=3.1$.
Applying the colour--colour method of \citet{Rodriguez2019C3,Rodriguez2021Iron} to nine epochs of $BVI$ photometry between 34 and 74~d after explosion gives $A_{V,\rm host}=3.17\pm0.34$~mag, consistent with the $(g-r)$ estimate.

All three objects generally become redder, consistent with photospheric cooling during early expansion and slower colour evolution during recombination \citep[e.g.][]{deJaeger2018MNRAS.476.4592D}. With the adopted host-extinction correction, SN~2025mvn starts near zero colour and reddens only modestly over the observed interval. Its comparison with the template is not independent of the extinction estimate, which uses the same colour curve. SN~2025ngs and SN~2025pjx follow similar early trends and become redder than the mean template at later epochs, with greater scatter in SN~2025ngs.

\subsection{Bolometric light curves}
\label{subsec:bolometric_light_curves}

We constructed the bolometric light curves and the evolution of the blackbody temperature and radius of SN~2025mvn, SN~2025ngs, and SN~2025pjx using \textsc{SuperBol} \citep{Nicholl2018RNAAS...2..230N}. The extinction-corrected multiband photometry was interpolated to the reference-band epochs to construct spectral energy distributions (SEDs), with constant-colour extrapolation where needed. We integrated each SED over the observed wavelength range and estimated the missing ultraviolet and infrared flux using a single-temperature Planck fit, following the approach commonly applied to Type~II SNe \citep[e.g.][]{Faran2018MNRAS.473..513F}. No spectrum-based $K$-correction was applied. All phases quoted in this subsection are measured in the SN rest frame relative to the adopted explosion epochs.

Figure~\ref{fig:three_sn_bb_evolution} shows the resulting luminosity, temperature, and radius evolution. The highest blackbody-corrected luminosities in our data are $\log_{10}(L_{\rm bol,BB}/{\rm erg\,s^{-1}})=43.03\pm0.10$, $42.51\pm0.05$, and $43.16\pm0.07$ for SN~2025mvn, SN~2025ngs, and SN~2025pjx, respectively, at approximately 11.2, 3.1, and 2.7~d after explosion. The corresponding blackbody temperatures are $(10.8\pm1.2)\times10^{3}$, $(15.7\pm1.1)\times10^{3}$, and $(20.9\pm1.4)\times10^{3}$~K. All three objects subsequently cool rapidly to approximately $(5$--$7)\times10^{3}$~K as their effective blackbody radii increase. The radii reach $(2.26\pm0.50)\times10^{15}$, $(1.56\pm0.30)\times10^{15}$, and $(1.65\pm0.36)\times10^{15}$~cm at approximately 65, 69, and 63~d after explosion, respectively, before declining at later epochs.

This evolution is qualitatively consistent with the cooling and expansion of an initially hot, optically thick photosphere, as also observed in supernovae with early CSM interaction \citep[e.g.][]{Yaron2017NatPh..13..510Y,JacobsonGalan2024ApJ...970..189J}. However, the inferred blackbody radius is an effective photospheric radius, not a direct measurement of the outer CSM radius. Broadband light curves alone cannot uniquely separate emission from the ejecta and CSM interaction \citep{Dessart2023A&A...677A.105D}. The late-time temperature and radius estimates should also be treated with caution, particularly when the blue-band coverage becomes sparse.

\begin{figure*}[!tp]
 \centering
 \includegraphics[width=0.85\linewidth]{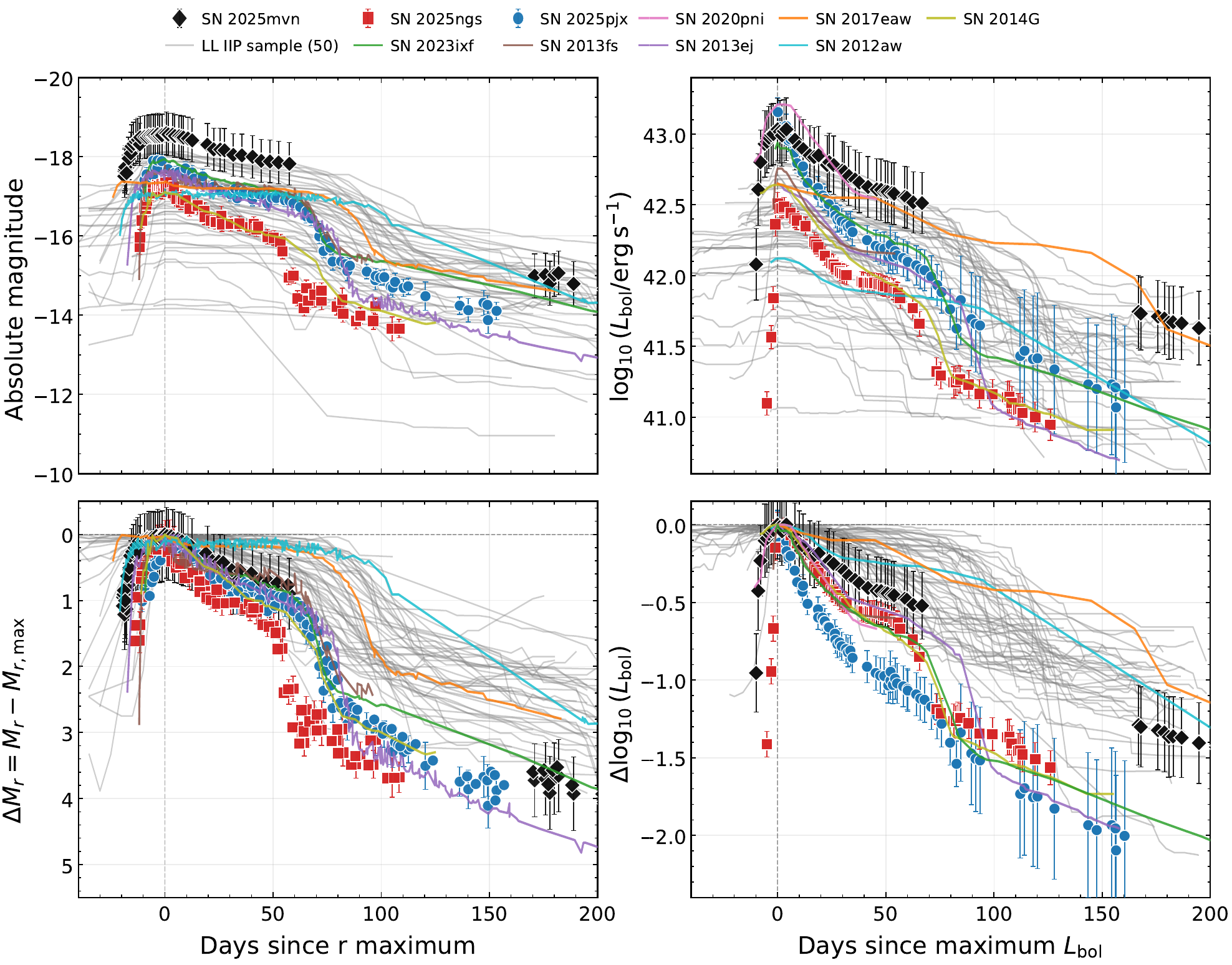}
\caption{Optical ($r/R$, left) and bolometric (right) light curves of SNe~2025mvn (black diamonds), 2025ngs (red squares), and 2025pjx (blue circles) compared with literature SNe~II. The lower panels show the curves relative to peak. We use fitted optical maxima (Sect.~\ref{subsec:Photometric evolution}) for our SNe and the brightest observed points for comparison SNe. Grey curves show 50 SNe~II selected for sampling and phase coverage. Error bars denote $1\sigma$ uncertainties. The optical comparison data for SNe~2012aw, 2013ej, 2013fs, 2014G, 2017eaw, and 2023ixf are drawn from \citet{Bose2013MNRAS.433.1871B,CmpMunari2013,CmpDallOra2014,CmpYuan2016,CmpRubin2016,Valenti2016MNRAS.459.3939V,CmpDeJaeger2019,CmpTsvetkov2018,CmpZheng2025}. Optical and bolometric data for SN~2013ej are also taken from \citet{CmpHuang2015}; the other bolometric and pseudo-bolometric comparison curves are from \citet{CmpBose2016,Yaron2017NatPh..13..510Y,CmpButaKeel2019,Terreran2022ApJ...926...20T,CmpVinko2025}.}
\label{fig:lc_comparison}
\end{figure*}

\begin{figure*}[!tp]
    \centering
    \includegraphics[width=0.83\linewidth]{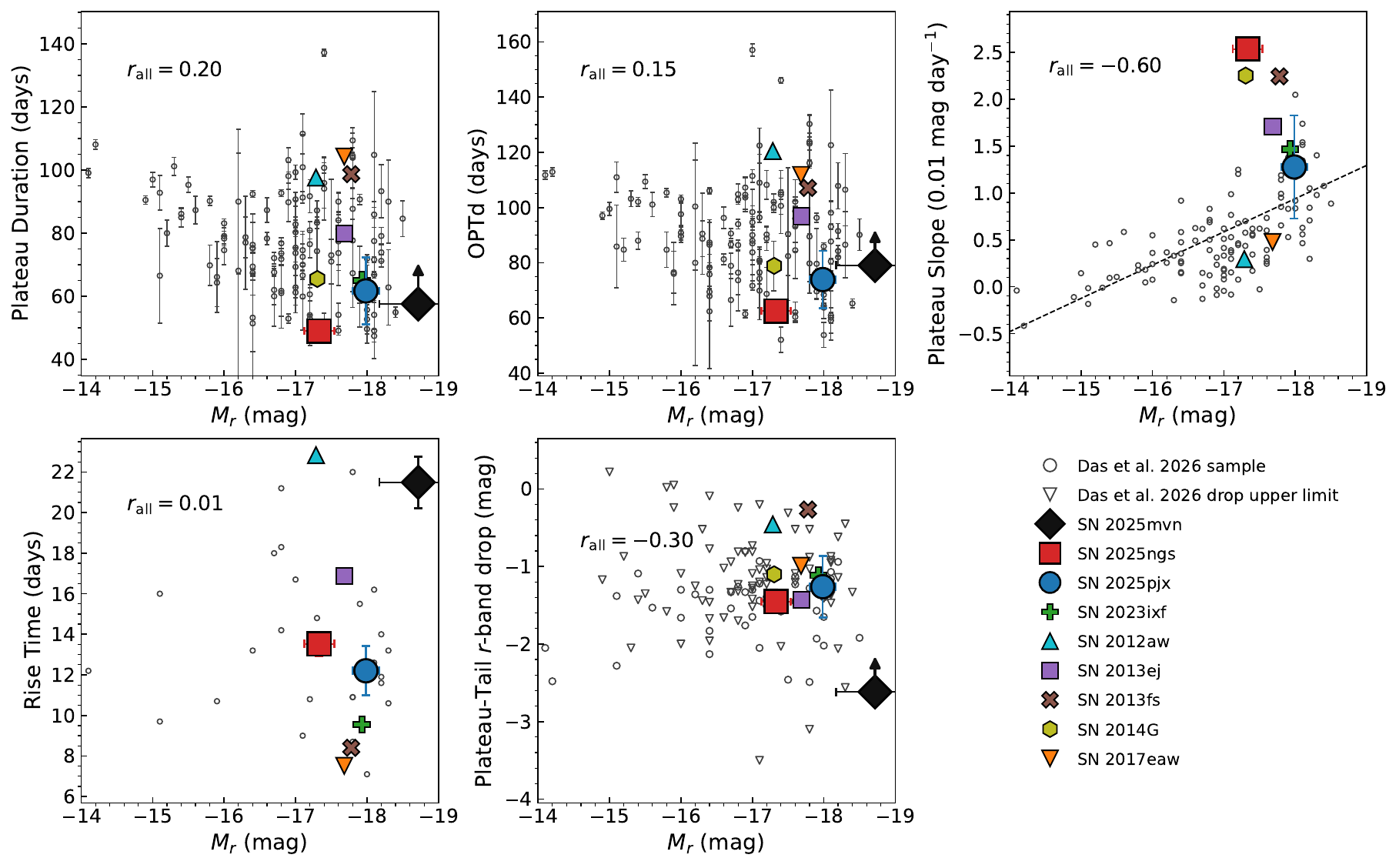}
\caption{Type~IIP light-curve parameters versus peak $r$-band absolute magnitude. Grey circles show the ZTF CLU sample \citep[Table~A of the latter study]{Das2025PASP..137d4203D,Das2026PASP..138b4204D}; inverted triangles mark upper limits on the plateau-to-tail drop. Coloured symbols mark comparison objects (sources in Fig.~\ref{fig:lc_comparison}). For our SNe we use the peaks from Sect.~\ref{subsec:Photometric evolution} and show $1\sigma$ errors. Arrows for SN~2025mvn mark lower limits on the plateau duration and OPTd and a drop constrained by the first post-gap tail point. Pearson's $r_{\rm all}$ and the unweighted fit to the plateau slopes (dashed line) use all samples but exclude limits. Differences in the definitions of plateau duration and OPTd may affect the corresponding correlations.}
    \label{fig:lc_parameter_space}
\end{figure*}
\subsection{$^{56}$Ni mass from the radioactive tail}
\label{subsec:56Ni mass from the radioactive tail}

We estimate the synthesized $^{56}$Ni masses from the blackbody-corrected bolometric tail luminosities using the prescription of \citet{Hamuy2003ApJ...582..905H}, assuming that the emission is powered by $^{56}$Co decay with complete $\gamma$-ray trapping. We normalized the decay curves to the tail luminosities over rest-frame phases of 178--269, 84--129, and 115--163~d after explosion for SNe~2025mvn, 2025ngs, and 2025pjx, respectively (see the top panels of Fig.~\ref{fig:three_sn_bb_evolution}). The corresponding $^{56}$Ni masses are $0.20^{+0.14}_{-0.08}$, $0.026^{+0.006}_{-0.005}$, and $0.05^{+0.02}_{-0.01}\,M_\odot$, respectively.

The bolometric tail decline rates of SNe~2025mvn, 2025ngs, and 2025pjx are $0.91$, $1.73$, and $1.64$~mag~$(100~{\rm d})^{-1}$, respectively. Although the latter two rates are higher than the $0.98$~mag~$(100~{\rm d})^{-1}$ expected for fully trapped $^{56}$Co decay, neither difference is statistically significant. Following \citet{Rodriguez2021Iron}, we tested whether the $^{56}$Ni masses inferred at individual epochs under complete trapping decrease systematically with time. We find no significant evidence for such a decline in any of the three SNe and therefore apply no correction for $\gamma$-ray leakage. Under complete trapping, the decay luminosity relation of \citet{Rodriguez2021Iron} gives $^{56}$Ni masses about 6\% lower than the Hamuy estimates, well within the quoted uncertainties. Incomplete $\gamma$-ray trapping would lead us to underestimate the nickel mass, whereas residual CSM interaction would have the opposite effect.

For all three SNe, the quoted uncertainties include contributions from the fitted tail luminosity, distance modulus, extinction, and explosion epoch. The adopted distance-modulus uncertainties are 0.49~mag for SN~2025mvn and 0.15~mag each for SNe~2025ngs and 2025pjx. The extinction contribution is approximate. Correlated uncertainties from the SED extrapolation and systematic uncertainties from the assumed power source and $\gamma$-ray trapping are not included.

\subsection{Comparison with other Type~IIP SNe}
\label{subsec:Comparison with other Type~IIP sample}
\label{sec:lc_parameter_space}

\begin{figure*}[!tp]
\centering
\includegraphics[width=0.78\linewidth]{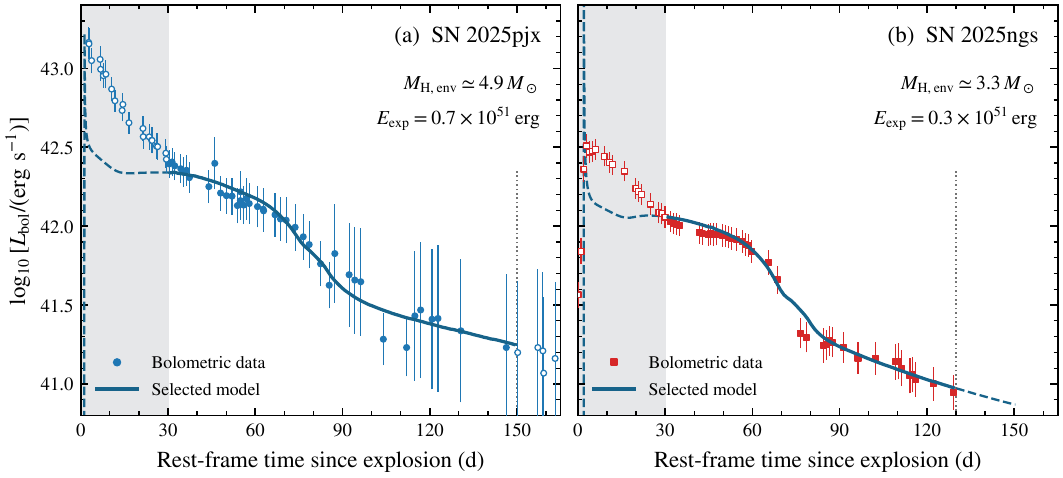}
\caption{Bolometric light curves of SNe~2025pjx (a) and 2025ngs (b) and their best-fitting \textsc{mesa}+\textsc{SuperSNEC} models. Filled points and solid curves show the observations and models within the fitting windows; open points and dashed curves show them outside. Shading marks the first 30~d after explosion, and dotted lines mark the end of each fitting window.}
\label{fig:hydro_bolometric}
\end{figure*}

\begin{figure}[t]
\centering
\includegraphics[width=\columnwidth]{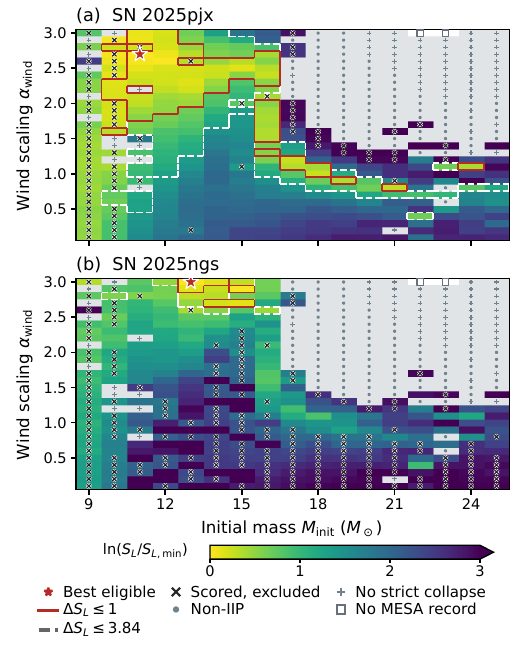}
\caption{Luminosity scores in the initial-mass--wind-scaling plane for SNe~2025pjx (a) and 2025ngs (b). Colours show $\ln(S_L/S_{L,\min})$, using the lowest score over explosion energies in each cell. A cross marks cells where only excluded models have a score. The star marks the best eligible model; red solid and white dashed outlines enclose eligible models with $\Delta S_L\leq1$ and $\Delta S_L\leq3.84$, respectively. On grey cells, dots mark progenitors that reached core collapse but failed the Type~IIP criteria; plus signs mark tracks that did not reach the collapse criterion. Open squares indicate no \textsc{mesa} record.}
\label{fig:hydro_initial_wind}
\end{figure}

\begin{figure}[t]
\centering
\includegraphics[width=\columnwidth]{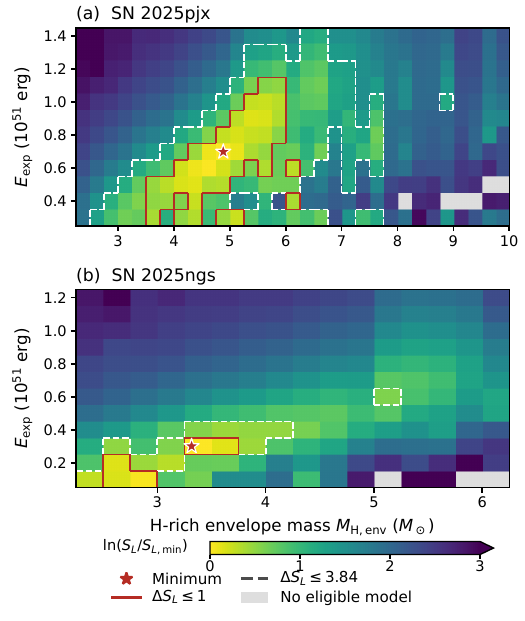}
\caption{Hydrogen-rich envelope mass and explosion energy for SNe~2025pjx (a) and 2025ngs (b). Each cell shows the lowest score over initial mass and wind scaling in a $0.25\,M_\odot$ envelope-mass bin at the indicated energy. The colour scale, star, and outlines are as in Fig.~\ref{fig:hydro_initial_wind}; grey cells contain no eligible model.}
\label{fig:hydro_henv_energy}
\end{figure}

We selected well-sampled literature light curves to compare individual events (Fig.~\ref{fig:lc_comparison}) and used the ZTF CLU sample of \citet{Das2026PASP..138b4204D} for the population comparison (Fig.~\ref{fig:lc_parameter_space}). We focus on peak brightness, plateau duration, and decline rate.

SN~2025mvn, SN~2025ngs, and SN~2025pjx reach peak absolute $r/R$-band magnitudes of $-18.72\pm0.54$, $-17.33\pm0.21$, and $-17.99\pm0.18$~mag, respectively. All three lie in the brighter half of the 50-object light-curve comparison sample, whose median peak magnitude is approximately $-17.08$~mag. SN~2025mvn is the brightest at optical maximum, whereas SN~2025pjx has the highest observed bolometric luminosity.

We measure the plateau duration from optical maximum to the onset of the plateau-to-tail transition, and the optically thick phase duration (OPTd) from explosion to the same endpoint. The fitted OPTd values are approximately 74~d for SN~2025pjx and 63~d for SN~2025ngs. For SN~2025mvn, the transition fell in an observational gap, so the last detection before the gap sets lower limits of about 58~d on the plateau duration and 79~d on the OPTd.

By 50~d after optical maximum, SNe~2025mvn, 2025ngs, and 2025pjx had faded by approximately 0.90, 1.22, and 0.87~mag, respectively, compared with a median decline of 0.42~mag for the light-curve comparison sample. SN~2025ngs has the fastest optical decline over this interval. The bolometric evolution gives a different ordering: the corresponding declines at 50~d after bolometric maximum are 0.44, 0.59, and 1.00~dex, respectively, making SN~2025pjx the fastest-declining object and SN~2025mvn the slowest.

Taken together, the comparisons identify SN~2025pjx and SN~2025ngs as relatively luminous events with short plateaus and rapid post-maximum declines within the broader Type~II population. We did not observe the plateau-to-tail transition of SN~2025mvn and can therefore give only a lower limit on its plateau duration.

\subsection{Hydrodynamical constraints on the hydrogen-rich envelope}
\label{sec:hydrodynamical_modelling}

We compared the bolometric light curves of SNe~2025pjx and 2025ngs with a grid of \textsc{mesa}+\textsc{SuperSNEC} models. Similar models have been used for SNe~2018gj and 2023ixf \citep{HydroTeja2023,HydroFang2025}. We varied three parameters: the initial mass $M_{\rm init}$, the wind scaling factor $\alpha_{\rm wind}$, and the explosion energy $E_{\rm exp}$. We multiplied the mass-loss rate given by the Dutch prescription in \textsc{mesa} by $\alpha_{\rm wind}$ during stellar evolution. Thus $\alpha_{\rm wind}=1$ leaves the prescribed rate unchanged, while $\alpha_{\rm wind}>1$ increases it. We held the $^{56}$Ni mass and mixing prescription fixed for each SN. The models contain no CSM. To reduce the contribution of early CSM interaction to the fits, we excluded the first 30~d after explosion. Any substantial interaction at later phases could bias the inferred envelope masses and explosion energies. We ranked the models using a luminosity score $S_L$ based on the mean squared, uncertainty-normalised residuals in $\log L$ (Appendix~\ref{app:hydro_methods}). The fitting intervals were 30--150~d for SN~2025pjx and 30--130~d for SN~2025ngs. Both preferred models reproduce the overall decline after day~30 and the transition from the plateau to the radioactive tail (Fig.~\ref{fig:hydro_bolometric}). We did not model SN~2025mvn because its plateau-to-tail transition was not observed.

For SN~2025ngs, the models within the inner contour in Fig.~\ref{fig:hydro_initial_wind} span initial masses of $13$--$15\,M_\odot$ and have $\alpha_{\rm wind}\simeq3$, corresponding to wind mass-loss rates about three times those of the unscaled Dutch prescription. For SN~2025pjx, a much wider range of initial masses and wind scaling factors can reproduce the plateau because different combinations leave similar hydrogen-rich envelope masses at explosion.

The plateau light curve is more sensitive to the mass of the retained hydrogen-rich envelope, $M_{\rm H,env}=M_{\rm final}-M_{\rm He,core}$, than to the helium-core mass \citep{Dessart2019A&A...625A...9D,HydroGoldberg2020}. The plateau light curve therefore constrains the retained envelope mass more tightly than the progenitor's initial mass.
Envelope mass and explosion energy are correlated in the light-curve fits (Fig.~\ref{fig:hydro_henv_energy}). For SN~2025pjx, models with luminosity scores within one point of the minimum ($\Delta S_L \equiv S_L-S_{L,\min}\leq1$) span hydrogen-rich envelope masses of $3.6$--$6.2\,M_\odot$ and explosion energies of $(0.3$--$1.1)\times10^{51}$~erg. For SN~2025ngs, the corresponding ranges are $2.6$--$3.6\,M_\odot$ and $(0.1$--$0.3)\times10^{51}$~erg. The envelope mass inferred for SN~2025ngs is consistent with the $3.3^{+2.6}_{-0.7}\,M_\odot$ obtained by \citet{Ransome2026arXiv260505380R} from shock-cooling fits to the early light curve.

\section{Spectroscopy}
\label{sec:Spectroscopy}

\subsection{Spectroscopic evolution}
\label{sec:spectral_evolution}

\begin{figure*}[!tp]
    \centering
    \includegraphics[width=0.96\linewidth]{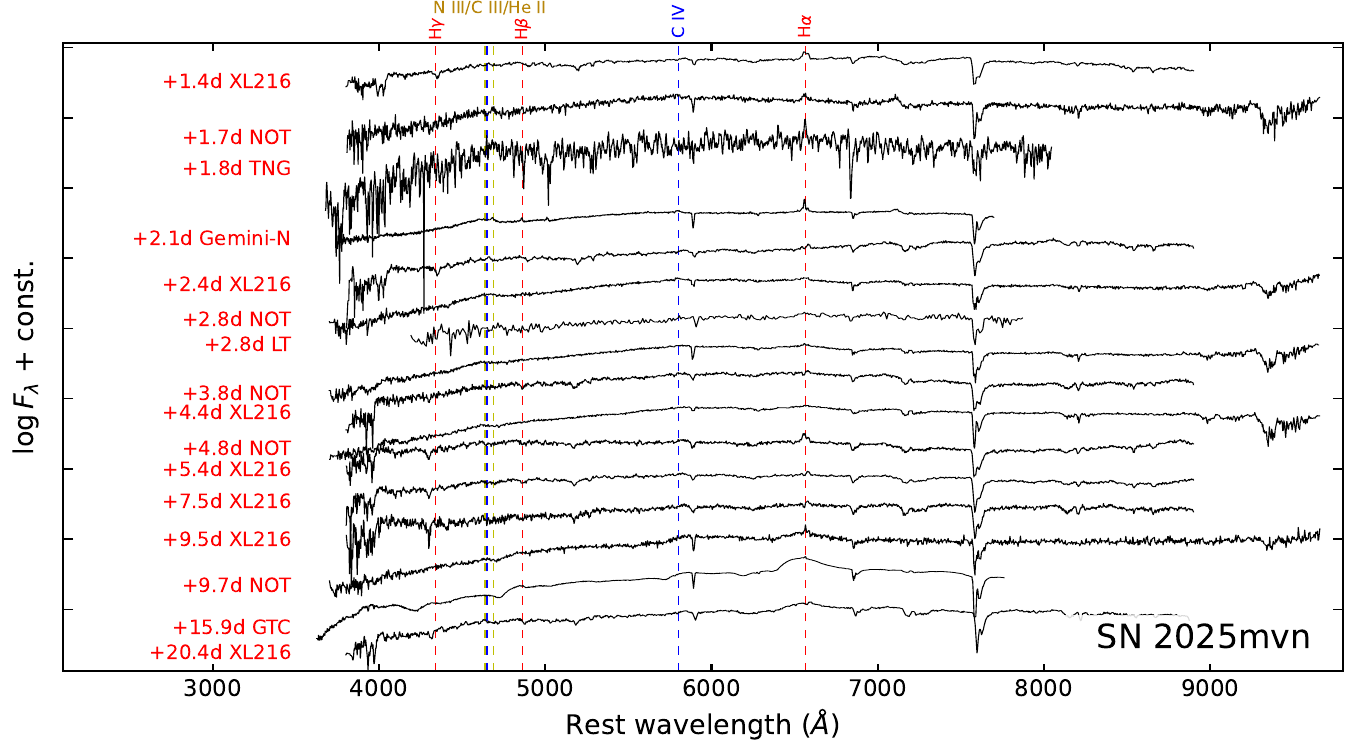}
\caption{Optical spectra of SN~2025mvn from $+1.4$ to $+20.4$~d after explosion, plotted as $\log F_\lambda$ with vertical offsets. Labels give observer-frame phases and telescopes. Vertical lines mark candidate flash-ionisation transitions at their rest wavelengths.}
    \label{fig:spec_mvn}
\end{figure*}

\begin{figure*}[!tp]
    \centering
    \includegraphics[width=0.96\linewidth]{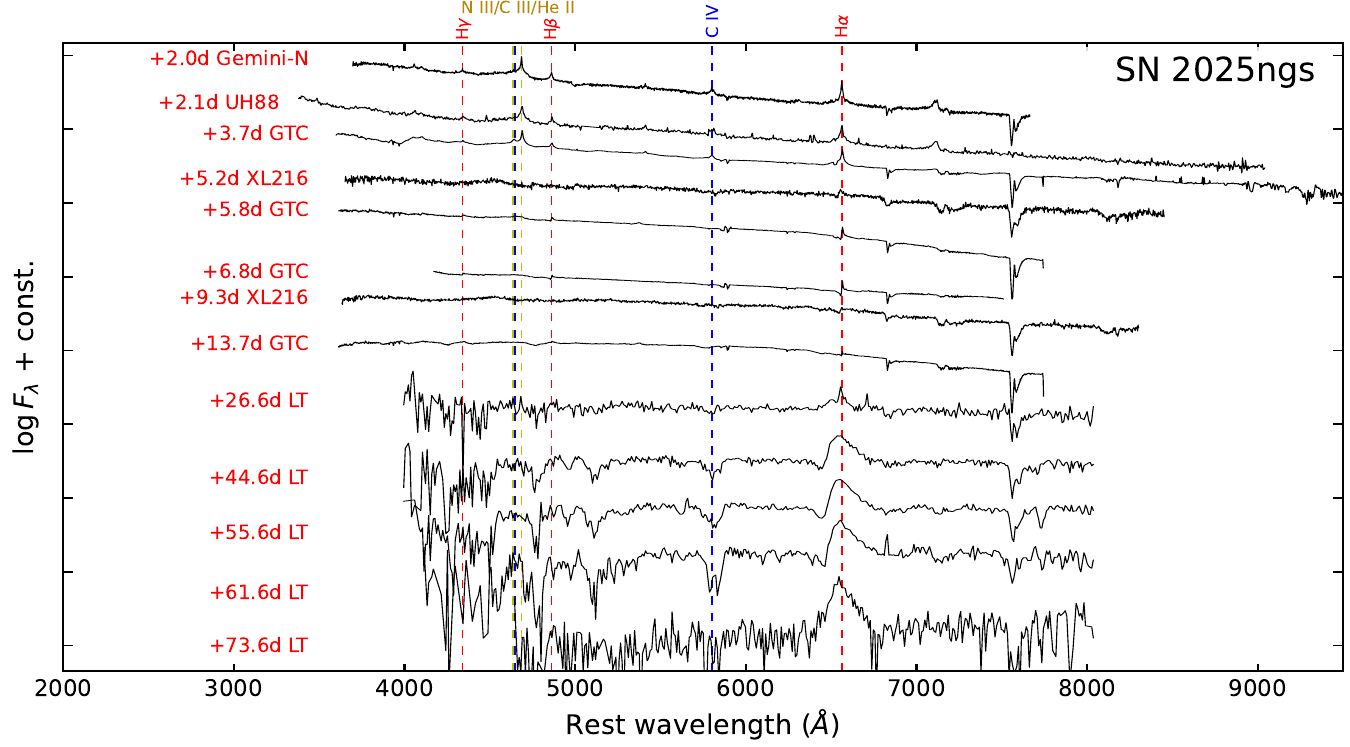}
\caption{As in Fig.~\ref{fig:spec_mvn}, but for SN~2025ngs ($+2.0$ to $+73.6$~d). The $+6.8$~d spectrum is limited to the wavelength range covered by the standard-star sensitivity function.}
    \label{fig:spec_ngs}
\end{figure*}

\begin{figure*}[!tp]
    \centering
    \includegraphics[width=0.96\linewidth]{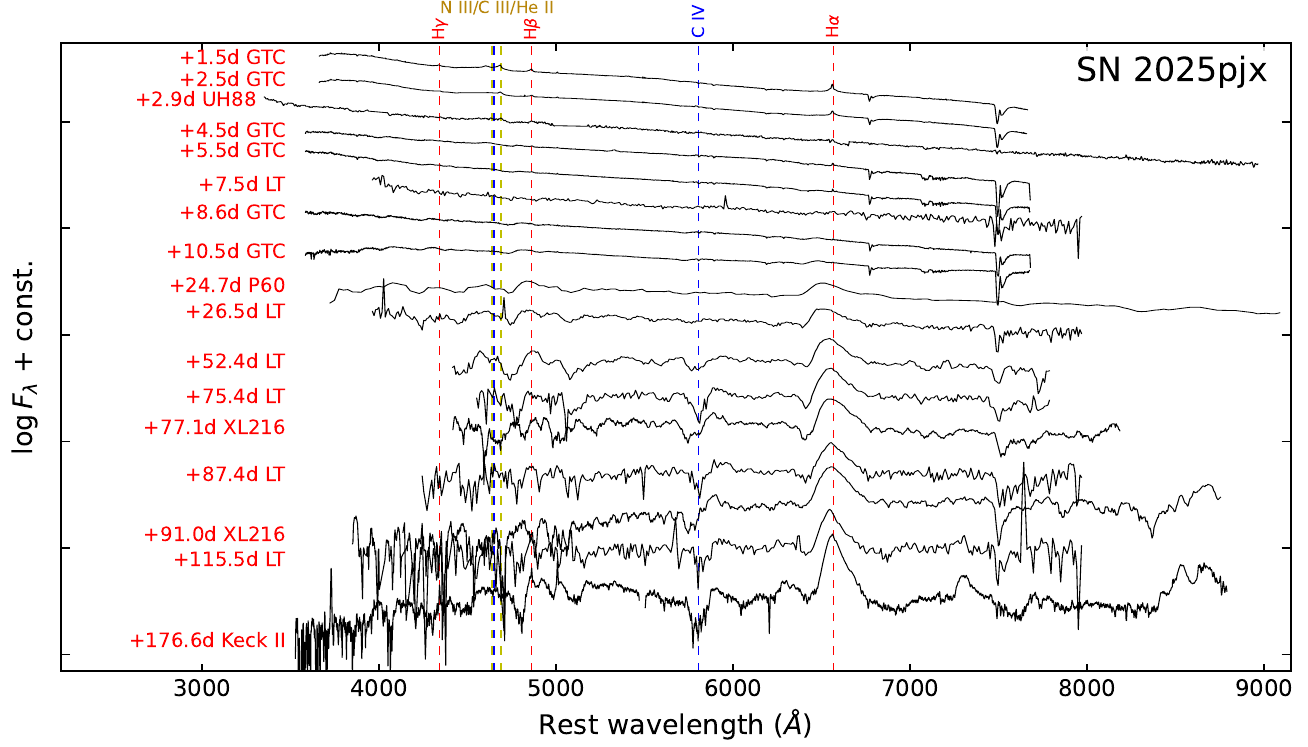}
\caption{As in Fig.~\ref{fig:spec_mvn}, but for SN~2025pjx ($+1.5$ to $+176.6$~d).}
    \label{fig:spec_pjx}
\end{figure*}

\begin{figure*}[!tp]
    \centering
    \includegraphics[width=0.85\linewidth]
    {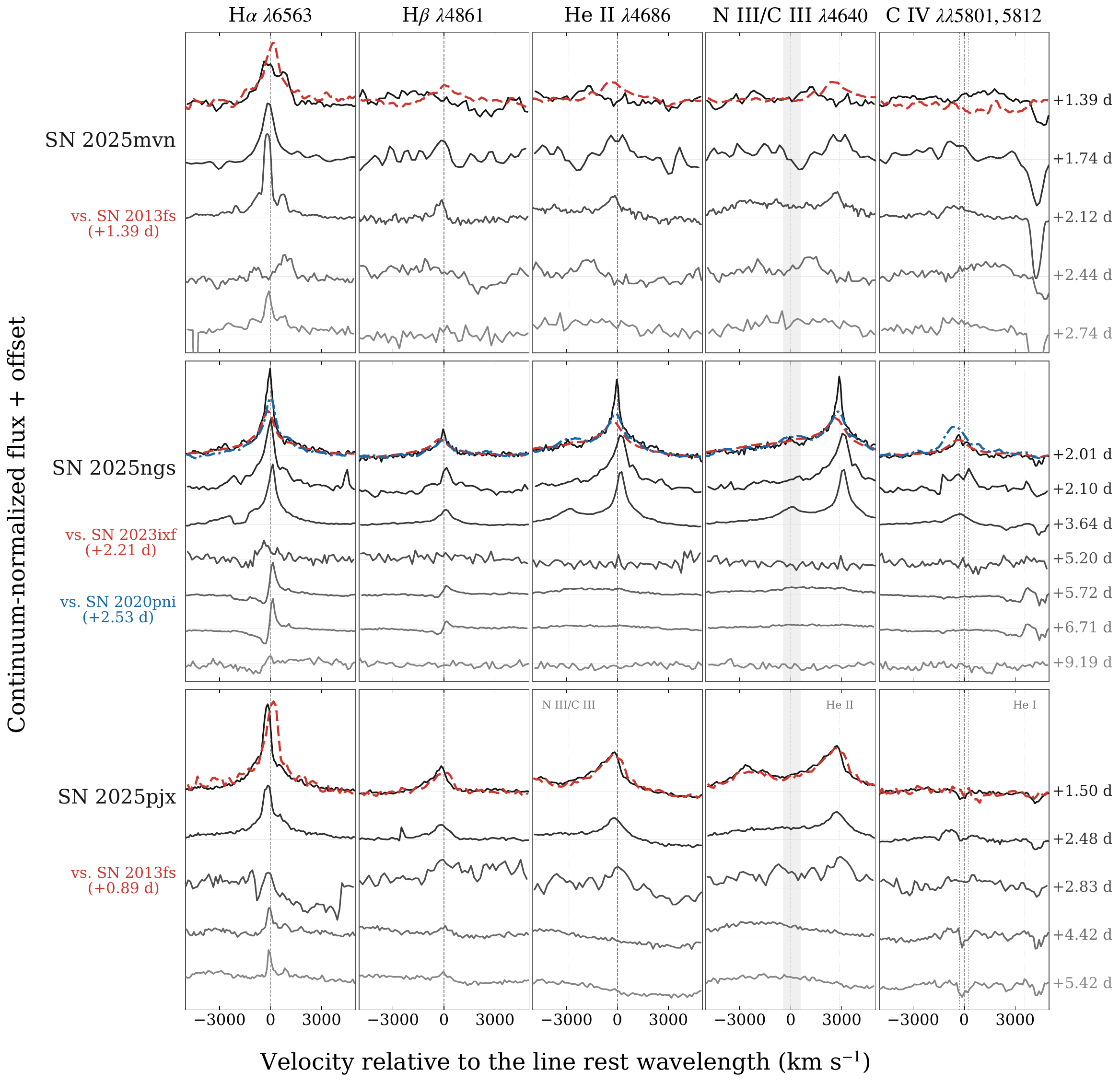}
    \caption{Rest-frame velocity-space evolution of SNe~2025mvn (top), 2025ngs
    (middle), and 2025pjx (bottom) around H$\alpha$, H$\beta$,
    He~\textsc{ii}~$\lambda4686$, N~\textsc{iii}/C~\textsc{iii}
    $\lambda4640$, and C~\textsc{iv}~$\lambda\lambda5801,5812$.
    Solid black-to-grey curves show our continuum-normalised spectra in
    chronological order, with rest-frame phases since explosion listed on the right.
    For SN~2025ngs, the weak excess at $+6.71$~d cannot be securely identified as He~\textsc{ii}; the $+5.72$ and $+9.19$~d spectra bound its flash duration (Sect.~\ref{subsec:flash_timescale}).
    Phase-matched spectra of SN~2013fs
    \citep{Yaron2017NatPh..13..510Y}, SN~2023ixf
    \citep{JacobsonGalan2023ApJ...954L..42J,
    Bostroem2023ApJ...956L...5B}, and SN~2020pni
    \citep{Terreran2022ApJ...926...20T} are overplotted as red dashed or
    blue dash-dotted curves. Dashed lines mark zero velocity, dotted lines
    mark neighbouring transitions, and shading identifies the
    $4640$~\AA\ blend. The SN~2025mvn $+1.74$~d spectrum was mildly
    smoothed for display.}
     \label{fig:flash_velocity_evolution}
\end{figure*}

Our spectroscopic data set comprises 46 optical spectra obtained with the Xinglong 2.16~m telescope, NOT, TNG, Gemini North, LT, GTC, UH88, P60, and Keck~II. Figures~\ref{fig:spec_mvn}--\ref{fig:spec_pjx} present the complete optical spectral sequences of SNe~2025mvn, 2025ngs, and 2025pjx, while Fig.~\ref{fig:flash_velocity_evolution} shows the early evolution of the principal flash features in velocity space. The complete sequences cover observer-frame phases of $+1.4$ to $+20.4$~d, $+2.0$ to $+73.6$~d, and $+1.5$ to $+176.6$~d, respectively. Wavelengths are corrected to the host-galaxy rest frame. Phases are given in the SN rest frame, $t_{\rm rest}=({\rm MJD}-t_{\rm exp})/(1+z)$, except in Figs.~\ref{fig:spec_mvn}--\ref{fig:spec_pjx} and Table~\ref{tab:spectroscopic_log}, which use observer-frame phases. The observing log and data reduction procedures are provided in Appendices~\ref{app:spectroscopic_log} and \ref{app:observations_data_reduction}, respectively.

The earliest spectra show narrow Balmer emission and high-ionisation lines. The emission complex around $4600$--$4700$~\AA\ is consistent with contributions from \ion{N}{iii} $\lambda\lambda4634,4641$, \ion{C}{iii} $\lambda\lambda4647,4650$, and \ion{He}{ii} $\lambda4686$. Such transient features are characteristic of photoionised circumstellar material (CSM) around young SNe~II \citep{Khazov2016ApJ...818....3K,Yaron2017NatPh..13..510Y,Bullivant2018MNRAS.476.1497B,Andrews2024ApJ...965...85A}.

SN~2025mvn shows conspicuous H$\alpha$ emission but comparatively weak high-ionisation structure. Its densely sampled early sequence traces the fading of the flash features and the emergence of broad Balmer P-Cygni profiles. The subsequent development of metal-line absorption marks the transition towards the photospheric spectrum of a normal hydrogen-rich SN~II \citep{Gutierrez2017ApJ...850...89G}.

At about two days after explosion, SN~2025ngs shows the most prominent high-ionisation features of the three SNe (Fig.~\ref{fig:flash_velocity_evolution}). Its $+2.01$~d spectrum shows strong H$\alpha$, H$\beta$, \ion{He}{ii} $\lambda4686$, and the \ion{N}{iii}/\ion{C}{iii} $\lambda4640$ complex, together with structure near \ion{C}{iv} $\lambda\lambda5801,5812$. The early profiles resemble those of SN~2023ixf at $+2.21$~d and SN~2020pni at $+2.53$~d, both associated with dense, nearby photoionised CSM \citep{Terreran2022ApJ...926...20T,JacobsonGalan2023ApJ...954L..42J,Bostroem2023ApJ...956L...5B}. The high-ionisation features remain conspicuous at $+3.64$~d, but the IIn-like electron-scattering morphology has largely disappeared by $+5.20$~d. A weak feature near \ion{He}{ii} $\lambda4686$ at $+6.71$~d is only a candidate residual whose significance depends on the local continuum; no corresponding feature is apparent at $+9.19$~d. Narrow Balmer emission persists to later phases as the spectrum evolves towards a conventional SN~II photospheric spectrum.

SN~2025pjx shows early H$\alpha$, \ion{He}{ii}, and $4640$~\AA\ profiles broadly similar to those of SN~2013fs at a comparable phase, but without equally prominent \ion{C}{iv} emission. Its high-ionisation features weaken markedly by approximately $+4.4$~d, while narrow Balmer emission remains detectable at approximately $+5.4$~d. The longer spectral sequence subsequently follows the development of broad hydrogen and metal-line features and extends into the nebular phase. The late-time spectrum is analysed separately in Section~\ref{sec:pjx_nebular}.

The strength and duration of the high-ionisation lines differ among the three SNe. Their rapid evolution is consistent with flash emission from spatially confined CSM \citep{Khazov2016ApJ...818....3K,Yaron2017NatPh..13..510Y,Bruch2023ApJ...952..119B}. However, line strengths depend on phase, density, ionising luminosity, composition, and radiative-transfer effects, so these differences do not establish an abundance sequence \citep{Dessart2023A&A...677A.105D,JacobsonGalan2024ApJ...970..189J}. The disappearance criterion and corresponding durations are discussed in Sect.~\ref{subsec:flash_timescale}.

\subsection{Duration of the flash features}
\label{subsec:flash_timescale}

Following \citet{Bruch2023ApJ...952..119B}, we use He~\textsc{ii} $\lambda4686$ to estimate the flash duration. The last spectrum with identifiable emission in this line sets the lower bound, $t_{\rm last}$; the first subsequent spectrum showing neither the line nor the associated broad emission feature sets the upper bound, $t_{\rm absent}$. Narrow Balmer emission alone does not qualify as a flash feature. We measure both phases from explosion in the SN rest frame and adopt their midpoint as the flash duration:
\begin{equation}
 t_{\rm flash}=\frac{t_{\rm last}+t_{\rm absent}}{2},\qquad
 \sigma_{t_{\rm flash}}^2=
 \left(\frac{t_{\rm absent}-t_{\rm last}}{2}\right)^2+
 \left(\frac{\sigma_{t_{\rm exp}}}{1+z}\right)^2,
 \label{eq:tiin_duration}
\end{equation}
where $\sigma_{t_{\rm exp}}$ is the observer-frame uncertainty in the explosion epoch. For each SN, the two bounding spectra are less than 14~d apart. The first clear non-detection in each case has a continuum signal-to-noise ratio above 15, estimated from the scatter about a local linear fit over 4100--4500~\AA.
The flash durations of SNe~2025mvn, 2025ngs, and 2025pjx are $2.94\pm0.88$, $7.45\pm1.75$, and $3.63\pm0.93$~d, respectively (Table~\ref{tab:three_sn_csm}B).

\begin{figure*}[!tp]
    \centering
    \includegraphics[width=0.75\linewidth]{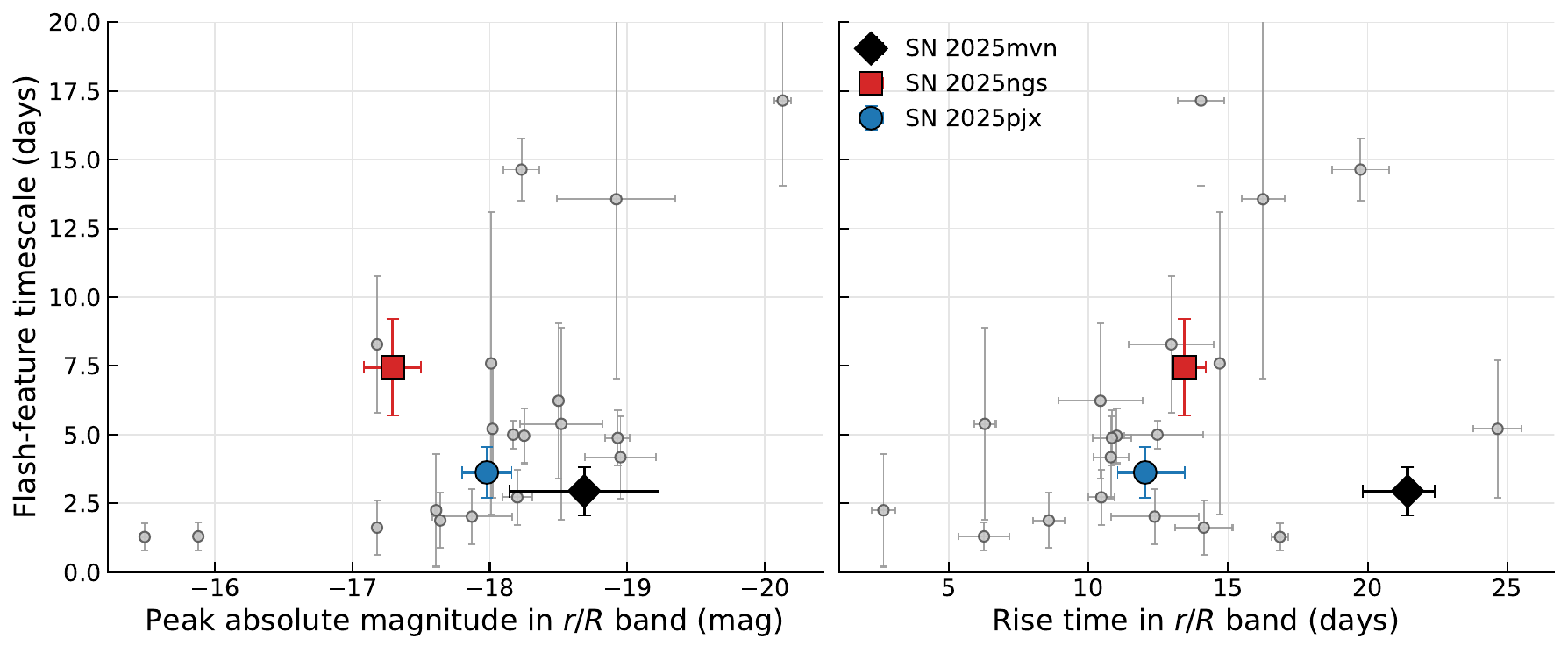}
\caption{Flash duration versus peak absolute magnitude (left) and rise time (right) in $r/R$ for SNe~2025mvn (black diamonds), 2025ngs (red squares), and 2025pjx (blue circles) and the $r$-band sample of \citet{Bruch2023ApJ...952..119B} (grey circles). Our times are in the rest frame. Vertical errors combine half the spectroscopic interval and the explosion-epoch uncertainty.}
    \label{fig:flash-timescale}
\end{figure*}

Figure~\ref{fig:flash-timescale} compares our three SNe with the $r$-band sample of \citet{Bruch2023ApJ...952..119B}, which has a median peak absolute magnitude of $-18.17$~mag and a median flash duration of $4.96$~d. Our three SNe span peak absolute magnitudes of $-18.72$ to $-17.33$~mag and flash durations of $2.94$--$7.45$~d, both within the observed ranges of the comparison sample.

We estimate the mass-loss rate from the measured flash duration, $t_{\rm flash}$, using the model-grid scaling of \citet{JacobsonGalan2024ApJ...970..189J}: \[ t_{\rm flash}\simeq 3.8\,{\rm d}\left(\frac{\dot{M}}{0.01\,M_\odot\,{\rm yr}^{-1}}\right). \] At the adopted wind speed of $50~{\rm km~s^{-1}}$, our three SNe have inferred mass-loss rates of order $10^{-2}\,M_\odot\,{\rm yr}^{-1}$ for the progenitor and explosion parameters of the grid.

\subsection{Comparison with CMFGEN circumstellar-interaction models}
\label{sec:cmfgen_comparison}

Early narrow emission lines with electron-scattering wings probe the dense, unshocked CSM surrounding the progenitor \citep{Yaron2017NatPh..13..510Y,Dessart2017A&A...605A..83D,Boian2020MNRAS.496.1325B}. We compared our spectral sequences with the public radiation-hydrodynamical models post-processed with the non-LTE radiative-transfer code \textsc{cmfgen} \citep{Hillier1998ApJ...496..407H,Dessart2017A&A...605A..83D,Dessart2023A&A...677A.105D,JacobsonGalan2024ApJ...970..189J}. These one-dimensional, spherically symmetric models explore different atmospheric structures, wind densities, and radial extents of the CSM. The comparison identifies preferred configurations within this discrete grid, rather than independently fitting all progenitor and CSM parameters.

The models r1w4, r1w5r, and r1w6 adopt mass-loss rates of $10^{-3}$, $5\times10^{-3}$, and $10^{-2}\,M_\odot\,{\rm yr}^{-1}$, respectively. The more extended wind models mdot1em3 and mdot1em2 adopt mass-loss rates of $10^{-3}$ and $10^{-2}\,M_\odot\,{\rm yr}^{-1}$, respectively. Details of the model parameters are given by \citet{Dessart2017A&A...605A..83D} for the r1 series and by \citet{Dessart2023A&A...677A.105D} for the extended wind models.

\begin{figure*}[!tp]
    \centering
    \includegraphics[width=0.795\linewidth]
    {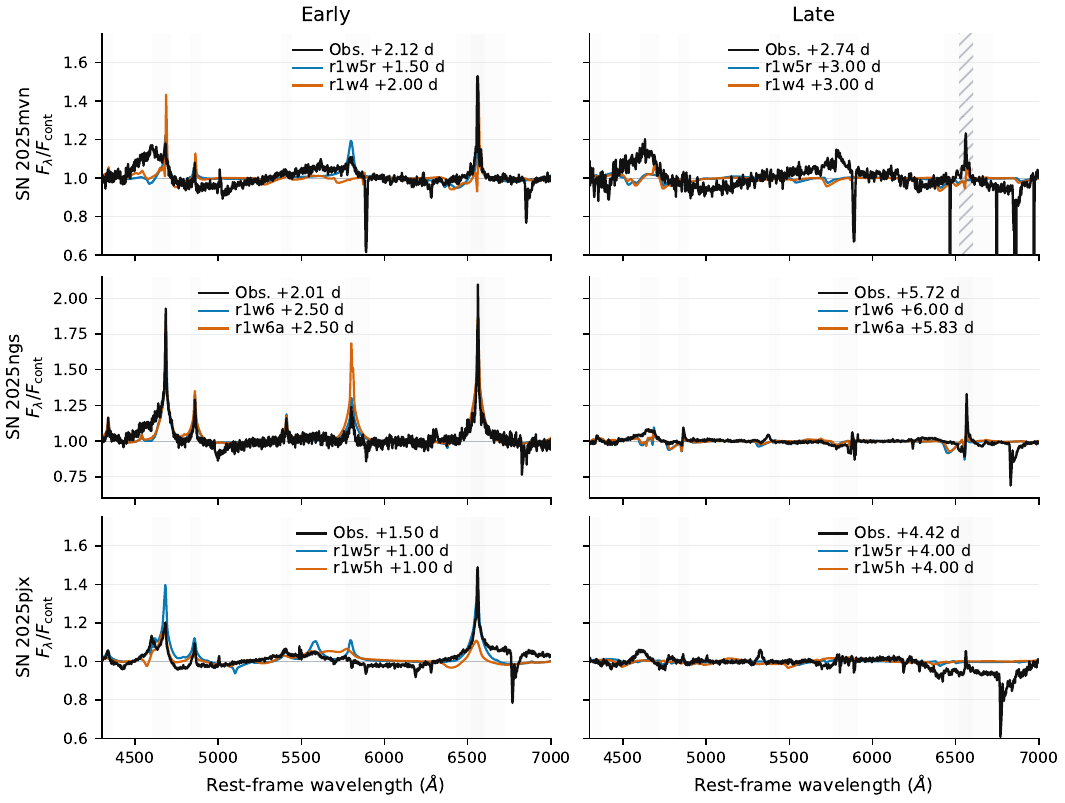}
\caption{Continuum-normalised spectra of SNe~2025mvn, 2025ngs, and 2025pjx (black, top to bottom) and the two highest-ranked \textsc{cmfgen} model families for each SN. Phases are rest-frame days since explosion. Grey bands mark the fitting intervals. Hatching marks the excluded H$\alpha$ core contaminated by host H\,II emission.}
    \label{fig:three_sn_cmfgen}
\end{figure*}

We matched the model spectra to the observed rest-frame phases and instrumental resolutions, and compared continuum-normalised H, He, C, and N line profiles across multiple epochs. We also check whether the models reproduce the disappearance of electron-scattering wings at the observed epochs. The continuum treatment, wavelength windows, phase matching, scoring prescription, and validation tests are described in Appendix~\ref{app:cmfgen_method}. For SN~2025mvn, we excluded the host-contaminated narrow H$\alpha$ core in the NOT spectra and the low-signal-to-noise Xinglong/BFOSC spectra. Representative comparisons are shown in Fig.~\ref{fig:three_sn_cmfgen}. We rank the models by how well they reproduce the observed evolution of the line profiles, without fitting the absolute luminosity or photometric rise time.

We express the wind-density scale as $\dot{M}_{50}\equiv\dot{M}(50~{\rm km\,s^{-1}}/v_{\rm w})$. Table~\ref{tab:three_sn_csm} lists the parameters of the preferred compact models (panel A) and the flash durations measured in Sect.~\ref{subsec:flash_timescale} (panel B).
\label{sec:cmfgen_results}

For SN~2025mvn, the compact-CSM model r1w5r remains highest ranked after masking the contaminated H$\alpha$ core. The lower-density r1w4 model has a composite score only 9.0\% higher, so the spectral morphology does not uniquely distinguish between these configurations. In both models the electron-scattering wings fade earlier than in the Gemini-N spectrum at $+2.12$~d.

For SN~2025ngs, the denser compact-CSM models r1w6 and r1w6a provide the preferred comparison, with r1w6a having a composite score 9.3\% above the minimum; the extended-wind model mdot1em2 is 28.9\% higher. The r1w6 and r1w6a models adopt the same mass-loss rate, but the dense CSM extends farther from the progenitor in r1w6a \citep{JacobsonGalan2023ApJ...954L..42J}. The preferred models have $\dot{M}_{50}\simeq10^{-2}\,M_\odot\,{\rm yr}^{-1}$, characteristic radii of $(5.0$--$6.3)\times10^{14}$~cm, and CSM masses of $0.030$--$0.044\,M_\odot$. The inferred configuration is broadly similar to the dense, nearby CSM discussed for SN~2023ixf \citep{Bostroem2023ApJ...956L...5B,JacobsonGalan2023ApJ...954L..42J}. If this material was expelled in an outflow at $50~{\rm km~s^{-1}}$, its radial extent corresponds to approximately 3--4~yr before explosion.

For SN~2025pjx, the compact-CSM model r1w5r ranks first, followed by the model with a more extended atmosphere, r1w5h. Their composite scores differ by 11.2\%. The r1w5r model adopts a mass-loss rate of $5\times10^{-3}\,M_\odot\,{\rm yr}^{-1}$. The two compact models have characteristic CSM radii of $(3.2$--$4.0)\times10^{14}$~cm and CSM masses of $0.010$--$0.036\,M_\odot$. These configurations resemble those considered for SN~2013fs \citep{Dessart2017A&A...605A..83D}. Both models lose their electron-scattering wings earlier than the spectra indicate. The lower-density, extended-wind model mdot1em3 has a composite score only 17.3\% above the minimum. Thus, the spectral comparison favours a compact configuration but does not uniquely determine the CSM extent or simultaneously reproduce the observed evolution of the wings.

The broad blue emission excess in SNe~2025mvn and 2025ngs is not fully reproduced by the grid. Similar ledge-like features have been discussed in other SNe~II, with possible contributions from blended emission and broad, blueshifted He\,II \citep{Hosseinzadeh2022ApJ...935...31H,Pearson2023ApJ...945..107P,Andrews2024ApJ...965...85A}. We do not assign a unique identification to this excess. Including an additional residual window over this region leaves the two highest-ranked model families unchanged for either object.

\begin{table*}[!tp]
\centering
\caption{CMFGEN model parameters and observed flash durations}
\label{tab:three_sn_csm}
\small
\setlength{\tabcolsep}{4pt}\begin{tabular}[t]{llcccc}
\hline\hline
\multicolumn{6}{l}{A. Parameters of the two highest-ranked compact models for each SN}\\
SN & Model & $t_{\rm IIn,model}$ & $\dot M_{50,\rm model}$ & $R_{\rm CSM}$ & $M_{\rm CSM}$\\
 & & (d) & ($M_\odot\,{\rm yr}^{-1}$) & (cm) & ($M_\odot$)\\
\hline
2025mvn & r1w5r & 1.4 & $5\times10^{-3}$ & $4.0\times10^{14}$ & 0.010\\
 & r1w4 & 1.4 & $10^{-3}$ & $5.0\times10^{14}$ & 0.0056\\
2025ngs & r1w6 & 3.5 & $10^{-2}$ & $5.0\times10^{14}$ & 0.030\\
 & r1w6a & 5.5 & $10^{-2}$ & $6.3\times10^{14}$ & 0.044\\
2025pjx & r1w5r & 1.4 & $5\times10^{-3}$ & $4.0\times10^{14}$ & 0.010\\
 & r1w5h & 0.9 & $3\times10^{-3}$ & $3.2\times10^{14}$ & 0.036\\
\hline
\end{tabular}\hspace{12pt}%
\begin{tabular}[t]{lcc}
\hline\hline
\multicolumn{3}{l}{B. Observed flash durations}\\
SN & Disappearance bracket (d) & $t_{\rm flash}$ (d)\\
\hline
2025mvn & 2.12--3.77 & $2.94\pm0.88$\\
2025ngs & 5.72--9.19 & $7.45\pm1.75$\\
2025pjx & 2.83--4.42 & $3.63\pm0.93$\\
\hline
\end{tabular}
\tablefoot{Panel A lists the fixed parameters of the compact models from \citet{Dessart2017A&A...605A..83D,JacobsonGalan2023ApJ...954L..42J,JacobsonGalan2024ApJ...970..189J}. In panel B, the flash duration is the midpoint between the last identifiable detection of He~\textsc{ii} $\lambda4686$ and the first subsequent spectrum showing neither the line nor the associated broad emission feature (Sect.~\ref{subsec:flash_timescale}). All times are measured from explosion in the SN rest frame. Mass-loss rates scale as $\dot M=\dot M_{50}(v_{\rm w}/50~{\rm km\,s^{-1}})$. For SN~2025pjx, the tabulated radii and masses refer to the compact models; an extended wind model also gives a comparable fit.}
\end{table*}

\subsection{Expansion-velocity evolution}
\label{subsec:Expansion-velocity evolution}

\begin{figure}
    \centering
    \includegraphics[width=1\linewidth]{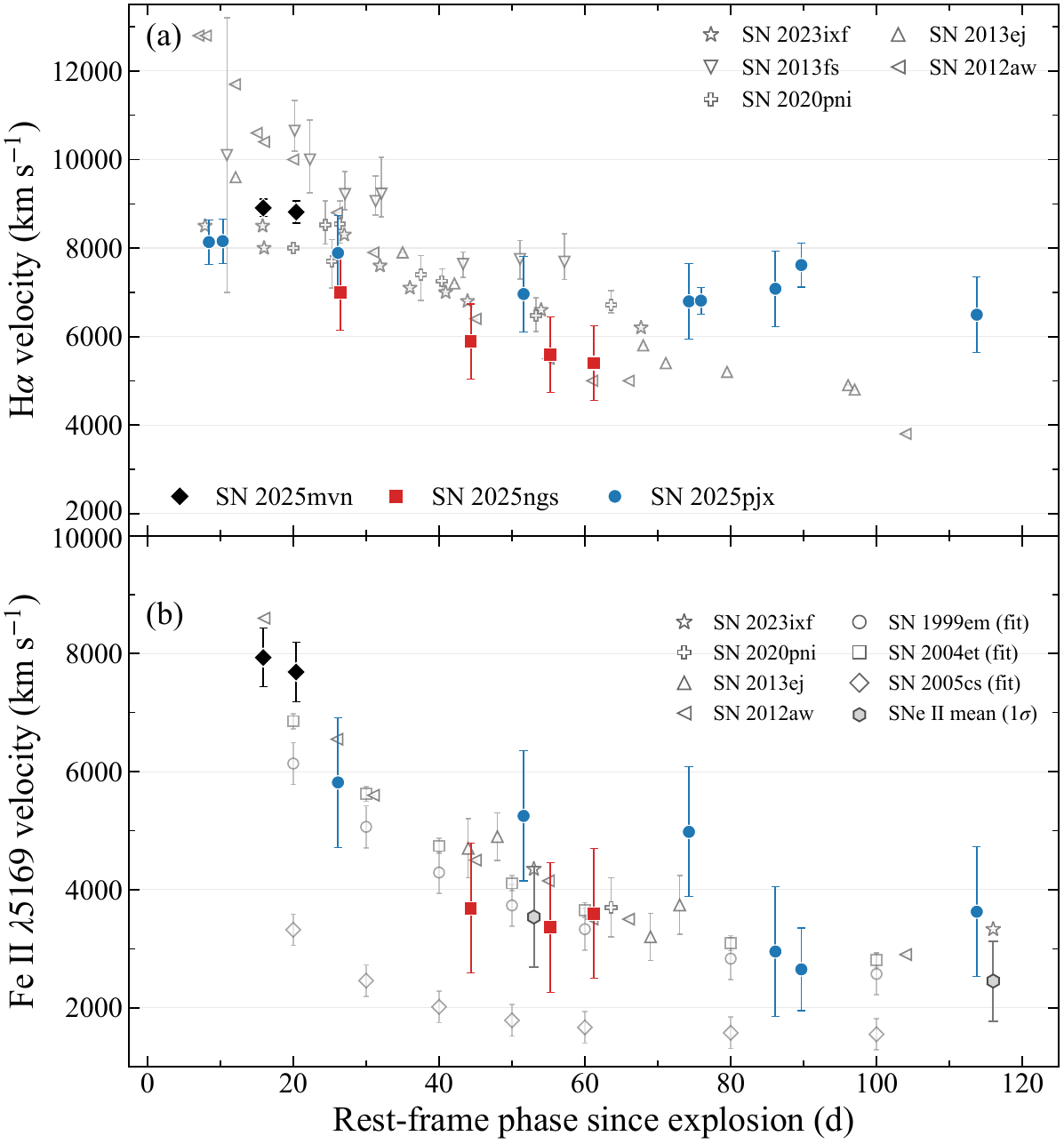}
\caption{H$\alpha$ (top) and Fe~II~$\lambda5169$ (bottom) velocities of SNe~2025mvn, 2025ngs, and 2025pjx (coloured symbols with uncertainties) versus rest-frame time since explosion. We include only identifiable Fe~II absorption troughs. Open symbols show SN~2012aw \citep{Bose2013MNRAS.433.1871B}, SN~2013ej \citep[photospheric velocities from spectral fits]{Dhungana2016ApJ...822....6D}, SN~2020pni \citep[approximate value]{Terreran2022ApJ...926...20T}, and SN~2023ixf \citep{Singh2024ApJ...975..132S}. For SNe~1999em, 2004et, and 2005cs, points and bars show the exponential fits of \citet{Gall2018A&A...611A..25G} and their rms scatter. Grey hexagons show the SN~II mean Fe~II velocity and $1\sigma$ dispersion at 53 and 116~d \citep{Gutierrez2017ApJ...850...89G,Singh2024ApJ...975..132S}.}
    \label{fig:ha-feii-velocity}
\end{figure}

Figure~\ref{fig:ha-feii-velocity} compares the H$\alpha$ and Fe~II~$\lambda5169$ velocities of our three SNe with those of well-observed SNe~II as a function of rest-frame time since explosion. The velocities generally decline with time, consistent with the photosphere receding into slower, deeper layers of the expanding ejecta. In all three objects, H$\alpha$ gives higher velocities than Fe~II~$\lambda5169$, consistent with its formation in the outer hydrogen-rich ejecta. The weaker Fe~II absorption generally forms closer to the continuum photosphere and provides a better proxy for the photospheric velocity, although phase-dependent systematic offsets remain possible \citep{Dessart2005A&A...439..671D,Takats2012MNRAS.419.2783T}.

The H$\alpha$ velocity of SN~2025pjx evolves relatively slowly during the plateau, and the apparent increase between 75.9 and 89.7~d is not statistically significant ($\simeq1.4\sigma$).

The Fe~II velocities broadly overlap those of the comparison SNe~II \citep{Bose2013MNRAS.433.1871B,Dhungana2016ApJ...822....6D,Terreran2022ApJ...926...20T,Gall2018A&A...611A..25G}. SN~2025mvn lies toward the high-velocity end at early phases, comparable to SN~2012aw, whereas SN~2025ngs follows the mean SN~II evolution. SN~2025pjx has relatively high plateau velocities but remains consistent with the observed SN~II distribution \citep{Gutierrez2017ApJ...850...89G,Singh2024ApJ...975..132S}. Overall, their velocity evolution is consistent with the observed range of normal SNe~IIP.

\subsection{Nebular spectrum of SN~2025pjx}
\label{sec:pjx_nebular}

We measured the integrated [O\,I] $\lambda\lambda6300,6364$ to [Ca\,II] $\lambda\lambda7291,7323$ flux ratio in the nebular spectrum of SN~2025pjx at a rest-frame phase of $+174$~d, following the diagnostic discussed by \citet{Chen2026A&A...714A.520C} and \citet{Ferrari2024A&A...687L..20F}. After subtracting a local pseudo-continuum and masking narrow terrestrial residuals in the unsmoothed, extinction-corrected spectrum, we obtain a ratio of 0.69. Varying the continuum and integration windows gives 0.60--0.87; this range reflects the sensitivity to the choice of windows, not a statistical confidence interval.

\begin{figure}[!htbp]
    \centering
    \includegraphics[width=\columnwidth]{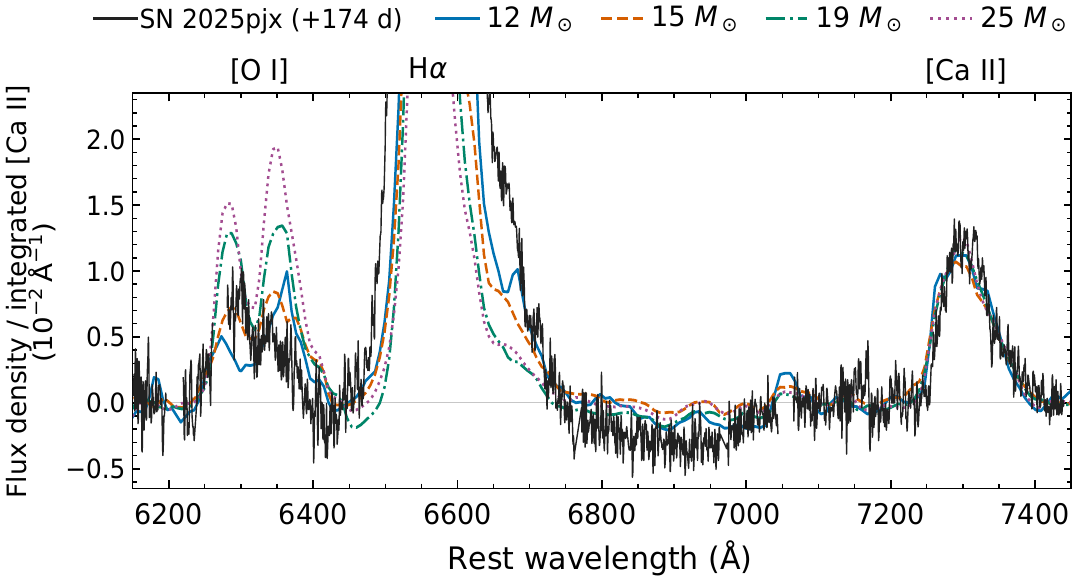}
\caption{SN~2025pjx at $+174$~d (black) and the $12$, $15$, $19$, and $25\,M_\odot$ models of \citet{Jerkstrand2014MNRAS.439.3694J} at $+212$~d (colours), in the rest frame. After pseudo-continuum subtraction, we normalise each spectrum by its [Ca\,II] flux (7200--7400~\AA) and integrate [O\,I] over 6200--6420~\AA. The H$\alpha$ peak is off scale. Gaps mark masked terrestrial residuals.}
    \label{fig:pjx_neb_ca_norm}
\end{figure}

Figure~\ref{fig:pjx_neb_ca_norm} compares the $+174$~d spectrum of SN~2025pjx with the $+212$~d nebular models of \citet{Jerkstrand2014MNRAS.439.3694J}, the closest epoch in the adopted grid. We apply the same continuum and integration windows to the data and models and normalise each spectrum by its integrated [Ca\,II] flux. The observed [O\,I]/[Ca\,II] ratio matches the $12\,M_\odot$ model at $+212$~d; the 15, 19, and $25\,M_\odot$ models produce stronger relative [O\,I] emission. The $+250$~d models bracket the observed ratio at 12 and $15\,M_\odot$. 
This comparison favours the low-mass end of the single-star model grid.
The phase mismatch, possible line blending, and uncertainties in continuum placement and relative flux calibration preclude a tighter mass constraint.

At $+174$~d, the broad H$\alpha$ emission of SN~2025pjx is asymmetric: the outer red wing is stronger than the outer blue wing at matched velocity offsets (Fig.~\ref{fig:spec_pjx}).
SN~1999em also showed enhanced redshifted H$\alpha$ emission at comparable phases, which \citet{Elmhamdi2003MNRAS.338..939E} attributed to stronger hydrogen excitation on the receding side of the ejecta as a result of an asymmetric $^{56}$Ni distribution. Uneven radioactive heating of the hydrogen-rich ejecta could likewise account for the stronger red wing in SN~2025pjx.

\section{Discussion}
\label{sec:discussion}
\subsection{Partially stripped hydrogen envelopes}
\label{sec:discussion_envelopes}

The short plateaus of SNe~2025pjx and 2025ngs are reproduced by models that retain $4.9$ and $3.3\,M_\odot$ of hydrogen-rich material, at explosion energies of $0.7\times10^{51}$ and $0.3\times10^{51}$~erg, respectively (Sect.~\ref{sec:hydrodynamical_modelling}). Compared with typical SNe~IIP, both progenitors retain less hydrogen-rich material available for recombination, resulting in shorter plateaus. For comparison, \citet{Hiramatsu2021ApJ...913...55H} inferred still smaller envelopes ($\simeq1.7\,M_\odot$) for three luminous short-plateau SNe, with initial masses of $18$--$22\,M_\odot$. Their single-star models required enhanced wind mass-loss efficiency to produce such low hydrogen-envelope masses. A high initial mass is not required by the nebular spectrum of SN~2025pjx: its [O\,I] emission relative to [Ca\,II] is closest to the $12\,M_\odot$ model at $+212$~d (Sect.~\ref{sec:pjx_nebular}). For SN~2025mvn, the plateau-to-tail transition was not observed, so we cannot make the same envelope-mass estimate.

Could ordinary single-star winds have removed this much of the envelope?
For SN~2025pjx, the light curve favours $\alpha_{\rm wind}\gtrsim2$ for single-star progenitors with $M_{\rm init}=12$--$15\,M_\odot$. For SN~2025ngs, the preferred models span $M_{\rm init}=13$--$15\,M_\odot$ and have $\alpha_{\rm wind}\simeq3$.
Thus the models remove envelope material by adopting wind mass-loss rates about three times those of the unscaled Dutch prescription ($\alpha_{\rm wind}=1$). Measurements of RSGs in clusters instead suggest that commonly used prescriptions already overestimate the mass lost through quiescent winds during the RSG phase \citep{Beasor2020MNRAS.492.5994B,Beasor2023MNRAS.524.2460B}. Ordinary winds alone are therefore a poor explanation for the small envelopes of SNe~2025pjx and 2025ngs. 

In the binary population models of \citet{Zapartas2019HydrogenRich}, some Type~II SN progenitors lose part of their hydrogen-rich envelopes through mass transfer to a companion.
In the \textsc{bpass} calculations of \citet{Eldridge2018LCpop}, interacting binaries produce a sequence of Type~II light curves as the retained hydrogen mass and ejecta mass vary. The wide-binary models of \citet{Ercolino2024AA685A58} provide an example in which Roche-lobe overflow leaves a partly stripped RSG. SN~2018gj gives an observational counterpart: \citet{Niu2026SN2018gj} inferred an envelope mass of $3.5\pm0.5\,M_\odot$ and found that a binary merger could explain both the properties of its directly detected RSG progenitor and the old age of the surrounding stellar population. Binary interaction could likewise account for the small hydrogen-rich envelopes of SNe~2025ngs and 2025pjx.

\subsection{Mass loss in the final years before explosion}
\label{sec:discussion_csm}

The early flash spectra reveal dense gas close to each star at explosion. For SN~2025mvn, the two compact models give radii of $(4.0$--$5.0)\times10^{14}$~cm and masses of $0.0056$--$0.010\,M_\odot$. The preferred compact models place $0.030$--$0.044\,M_\odot$ of CSM within $(5.0$--$6.3)\times10^{14}$~cm of SN~2025ngs, and $0.010$--$0.036\,M_\odot$ within $(3.2$--$4.0)\times10^{14}$~cm of SN~2025pjx (Table~\ref{tab:three_sn_csm}A). If the gas flowed out at the adopted $50~{\rm km\,s^{-1}}$, the material at the outer radii would have been expelled roughly $2$--$4$~yr before collapse across the three objects, and $3$--$4$~yr before collapse for SN~2025ngs. In stellar models this interval can overlap neon or oxygen burning \citep{Wu2021ApJ...906....3W}. The flash durations imply mass-loss rates of order $10^{-2}\,M_\odot\,{\rm yr}^{-1}$ at the same wind speed (Sect.~\ref{subsec:flash_timescale}). This is well above the roughly $10^{-5}\,M_\odot\,{\rm yr}^{-1}$ typical of quiescent RSG winds \citep{Beasor2020MNRAS.492.5994B,Beasor2023MNRAS.524.2460B}. For comparison, \citet{JacobsonGalan2024ApJ...970..189J} generally inferred rates of $10^{-3}\,M_\odot\,{\rm yr}^{-1}$ or less for SNe~II with weak flash-ionised He~\textsc{ii}. Our estimate lies near the upper end for their events with prominent He~\textsc{ii} but no N~\textsc{iii}; some events showing both lines reach $10^{-1}\,M_\odot\,{\rm yr}^{-1}$.

Did a companion also eject the gas responsible for the flash lines? In the \texttt{binary\_c} calculations of \citet{Zapartas2019HydrogenRich}, one-third to one-half of SN~II progenitors exchanged mass with a companion. Many subsequently merged or became single when the companion exploded; systems retaining both a substantial hydrogen envelope and a non-compact companion at collapse were generally wide. In a close binary, mass transfer can strip too much hydrogen for the star to produce a Type IIP SN. At large separations, mass transfer is less likely to eject the dense circumstellar gas in the final years before collapse. Mass transfer can persist until collapse in some wide binaries \citep{Ercolino2024AA685A58}, and the double-peaked early H$\alpha$ profile of SN~2025ngs suggests disk-like CSM \citep{Ransome2026arXiv260505380R}. Thus, even if a companion stripped part of the envelope earlier, we favour a process within the star over mass transfer as the trigger for the final episode of mass loss.

One possible trigger lies in the core. During late nuclear burning the energy generation rate depends steeply on temperature, and fluctuations in convective burning shells can excite waves \citep{SmithArnett2014Instability}. Where those waves dissipate matters. In the $15\,M_\odot$ RSG model of \citet{Fuller2017MNRAS.470.1642F}, they deposit energy near the base of the hydrogen envelope and launch a pressure wave that produces a mild surface outburst. In the hydrogen-poor models of \citet{Fuller2018MNRAS.476.1853F}, wave energy can be deposited closer to the surface and drive a stronger outflow. The partly stripped envelopes inferred for SNe~2025pjx and 2025ngs lie between these cases. With a thinner hydrogen envelope, waves excited in the core may carry energy to the outer layers more readily than in a red supergiant with an intact envelope.

A second possible trigger lies in the hydrogen envelope itself. \citet{YoonCantiello2010Pulsation} found that radial pulsations can grow rapidly in RSGs with high luminosity-to-mass ratios ($L/M$), and \citet{Goldberg2020PulsatingRSG} showed that large-amplitude pulsations can alter the density structure of the outer envelope before explosion. At comparable core luminosity, removing part of the envelope lowers the total stellar mass and raises $L/M$. At a given opacity this also raises the Eddington ratio, so the partly stripped envelope may be more susceptible to pulsational instability. Recent simulations show that the same RSG exploding at different pulsation phases can produce light curves ranging from Type~IIP to Type~IIL \citep{Bronner2025PulsatingRSG,Laplace2026PulsatingRSG}. Our light-curve models do not account for such pulsations, which may affect the inferred envelope masses and explosion energies. Short-plateau SNe with flash spectra offer an opportunity to study pre-supernova mass loss in red supergiants with different internal structures, particularly those that retain different hydrogen-envelope masses at explosion.

\section{Conclusions}
\label{sec:conclusions}

SNe~2025mvn, 2025ngs, and 2025pjx all showed early flash-ionisation features, but only the latter two were observed through the transition from the plateau to the radioactive tail. The early spectra probe the immediate circumstellar environments of all three SNe, while the plateau light curves constrain the hydrogen-rich envelope masses of SNe~2025ngs and 2025pjx.

The rest-frame flash durations, measured from the disappearance of He~\textsc{ii} $\lambda4686$, are $2.94\pm0.88$, $7.45\pm1.75$, and $3.63\pm0.93$~d for SNe~2025mvn, 2025ngs, and 2025pjx, respectively. The preferred compact \textsc{cmfgen} models have CSM outer radii of $(3.2$--$6.3)\times10^{14}$~cm and CSM masses of $0.0056$--$0.044\,M_\odot$ (Table~\ref{tab:three_sn_csm}, panel~A). At the adopted wind speed of $50~{\rm km\,s^{-1}}$, material at these radii would have been expelled roughly 2--4~yr before explosion. The flash durations imply mass-loss rates of order $10^{-2}\,M_\odot\,{\rm yr}^{-1}$ at the same wind speed (Sect.~\ref{subsec:flash_timescale}). A more extended wind model also fits SN~2025pjx nearly as well, and none of the models tested for SN~2025mvn reproduces both the line profiles and their evolution.

SNe~2025ngs and 2025pjx were relatively luminous and declined rapidly after optical maximum. Their transitions to the radioactive tail began about 63 and 74~d after explosion, respectively. For SN~2025mvn, the transition fell in an observational gap, so its plateau duration is only a lower limit. Fits to the bolometric light curves with CSM-free models favour retained hydrogen-rich envelope masses of $3.3\,M_\odot$ for SN~2025ngs and $4.9\,M_\odot$ for SN~2025pjx, with explosion energies of $0.3\times10^{51}$ and $0.7\times10^{51}$~erg, respectively. The plateaus constrain the remaining envelope mass more tightly than the initial stellar mass. For SN~2025pjx, the nebular [O\,I]/[Ca\,II] flux ratio of 0.69 is closest to the $12\,M_\odot$ single-star model at $+212$~d and does not require a high initial mass.

In our single-star grid, the best fits to SNe~2025ngs and 2025pjx require wind mass-loss rates about three times those of the unscaled Dutch prescription. This makes ordinary winds alone an unlikely explanation for their reduced envelopes. A companion may have stripped part of the hydrogen envelope earlier in the progenitor's evolution, but we favour a process within the star over ongoing binary mass transfer as the trigger for mass loss in the final years before collapse. A larger sample of Type~II SNe with spectra obtained in the first few days after explosion and light curves covering the plateau-to-tail transition would allow us to test whether mass loss in the final years before collapse varies with the hydrogen-envelope mass retained by red supergiants.

\section*{Data availability}

The photometric data for the three SNe presented in this study will be
available at the CDS via the catalogue associated with this article.
The spectra presented in this study will be made available through the
Weizmann Interactive Supernova Data Repository
(WISeREP; \citealt{Yaron2012PASP..124..668Y}).

\begin{acknowledgements}
      This work is funded by the Strategic Priority Research Program of the Chinese Academy of Sciences grants No.~XDB0550102 (part of No.~XDB0550100) and No.~XDB0550303 (part of No.~XDB0550300), the National Natural Science Foundation of China grant No.~12303051, and the China Manned Space Program No.~CMS-CSST-2025-A14. We thank Luca Izzo for his support of this work. K.C.P. acknowledges funding from the Gordon and Betty Moore Foundation through Grant GBMF13917 to UC Santa Cruz. ZG is supported by FONDECYT Iniciación project 11260176. This work is supported by the China-Chile Joint Research Fund (CCJRF No. 2301) and the Chinese Academy of Sciences South America Center for Astronomy (CASSACA) Key Research Project E52H540301. LZW is supported by the National Natural Science Foundation of China (NSFC; grant No. 12573050), the Scientific Research Foundation of Hainan Tropical Ocean University (No. RHDRCZK202622), the Chinese Academy of Sciences South America Center for Astronomy (CASSACA) Key Research Project E52H540301, and in part by the Chinese Academy of Sciences (CAS) through a grant to CASSACA. FP acknowledges support from the MICINN under grant numbers PID2022-141915NB-C21 and PID2022-137779OB-C44.
      The ZTF forced-photometry service was funded
      under the Heising--Simons Foundation grant \#12540303 (PI: Graham).
      This work made use of observations and services provided by XUANJI (Xinglong Universal Automatic Network for Joint transient Investigation), a distributed telescope network for high-cadence surveys of nearby galaxies and rapid follow-up of survey-detected transients. We acknowledge the XUANJI team and the participating observatories for the development.

      The authors used OpenAI's ChatGPT to assist with language editing. The authors reviewed and verified the AI-assisted content and take full responsibility for the final manuscript.
\end{acknowledgements}

\begin{appendix}

\section{Observations and data reduction}
\label{app:observations_data_reduction}

\subsection{Follow-up photometry}

We obtained optical and near-infrared images with TRT-SRO, the Liverpool Telescope, REM, and Xinglong-35cm. The Sun Yat-sen University (SYSU) 80~cm Infrared Telescope \citep{Dong2026AJ....171..371D}, operated and managed by the university's Department of Astronomy, also provided $J$-band data for SNe~2025ngs and 2025pjx. For the reduction procedure, see \citet{Wang2024A&A...691A.156W,Wang2025A&A...700A.156W}.

After subtracting host-galaxy templates for all three SNe, we measured magnitudes with \textsc{AutoPhOT} \citep{Brennan2022A&A...667A..62B}, calibrating the optical bands against Gaia field stars \citep{GaiaCollaboration2016A&A...595A...1G} and $J$ against 2MASS \citep{Skrutskie2006AJ....131.1163S}. Errors include measurement and zero-point uncertainties; artificial-source tests set the upper limits. We use Vega magnitudes for Johnson--Cousins and $J$ and AB magnitudes for Sloan, without $S$- or $K$-corrections.

\subsection{Public survey photometry}

For ATLAS forced photometry\footnote{\url{https://fallingstar-data.com/forcedphot/}} in $c$ and $o$ \citep{Tonry2018PASP..130f4505T,Smith2020PASP..132h5002S}, we treated each band separately, rejected points with flux errors above $4000~\mu$Jy or $\chi/N>100$, applied an 11-point rolling $3\sigma$ clip, and averaged fluxes in one-day bins.

We processed ZTF $g$ and $r$ forced photometry\footnote{\url{https://irsa.ipac.caltech.edu/data/ZTF/docs/forcedphot.pdf}} by field and filter \citep{Masci2019PASP..131a8003M}. Pre-explosion difference fluxes were consistent with zero, so we applied no baseline correction. For both surveys we report AB magnitudes at $\mathrm{S/N}>3$ and upper limits otherwise ($3\sigma$ for ATLAS, $5\sigma$ for ZTF).

ASAS-SN $g$ photometry comes from Sky Patrol \citep{Hart2023arXiv230403791H}. We used \textsc{SwiftPhotom}\footnote{\url{https://github.com/gterreran/Swift_host_subtraction}} for \textit{Swift}/UVOT \citep{Brown2009AJ....137.4517B}, subtracting host count rates where templates were available and retaining the native Vega system. 

\subsection{Spectroscopy}

We used facility-reduced one-dimensional spectra when available and otherwise performed standard long-slit reductions. We used spectrophotometric standards for flux calibration where available. We applied no further uniform telluric correction. For display, we trimmed noisy edges and shifted the wavelengths in Table~\ref{tab:spectroscopic_log} to the host rest frame (Sect.~\ref{sec:sample}).

\subsection{Optical peak measurements}
\label{app:optical_peak_measurements}

For the weighted quadratic fits in Sect.~\ref{subsec:Photometric evolution}, we used only $R/r$ detections within 8, 10, 12, or 15~d of the brightest point. For each window we repeated the fit for 5000 Monte Carlo realisations, drawing magnitudes from Gaussians centred on the measurements with the reported errors as standard deviations. We quote the median and 16th--84th percentiles of the pooled peak epochs.

These trials capture photometric errors and window sensitivity but not all systematics from combining filters, the $r$-to-$R$ transformation, or the model choice. We added $0.10$~mag in quadrature to the statistical peak-magnitude errors.

\newpage
\section{Photometric measurements}
\label{app:photometric_measurements}

\noindent\begin{minipage}{\columnwidth}
\captionsetup{type=table,skip=3pt}\centering
\caption{First five photometric measurements per SN (Fig.~\ref{fig:lc}).}

\label{tab:photometric_measurements}
\centering
\scriptsize\setlength{\tabcolsep}{1.5pt}\renewcommand{\arraystretch}{0.96}
\begin{tabular*}{\columnwidth}{@{\extracolsep{\fill}}lrrlrrll@{}}
\hline\hline
SN & MJD & Phase (d) & Filter & Mag. & Error & System & Source \\
\hline
2025mvn & 60804.380000 & $-23.760$ & orange & $>19.910$ & $\cdots$ & AB & ATLAS \\
2025mvn & 60805.390000 & $-22.750$ & orange & $>19.840$ & $\cdots$ & AB & ATLAS \\
2025mvn & 60808.370000 & $-19.770$ & orange & $>19.990$ & $\cdots$ & AB & ATLAS \\
2025mvn & 60811.260382 & $-16.880$ & $r$ & $>20.344$ & $\cdots$ & AB & ZTF \\
2025mvn & 60811.410000 & $-16.730$ & orange & $>20.030$ & $\cdots$ & AB & ATLAS \\
\hline
2025ngs & 60837.390000 & $+0.090$ & orange & 18.750 & 0.259 & AB & ATLAS \\
2025ngs & 60838.410000 & $+1.110$ & orange & 18.060 & 0.057 & AB & ATLAS \\
2025ngs & 60838.940492 & $+1.640$ & UVW1 & 16.441 & 0.098 & Vega & Swift/UVOT \\
2025ngs & 60838.941928 & $+1.642$ & $U$ & 16.488 & 0.109 & Vega & Swift/UVOT \\
2025ngs & 60838.942903 & $+1.643$ & $B$ & 17.287 & 0.121 & Vega & Swift/UVOT \\
\hline
2025pjx & 60846.530000 & $-9.140$ & orange & $>20.130$ & $\cdots$ & AB & ATLAS \\
2025pjx & 60848.350000 & $-7.320$ & orange & $>20.220$ & $\cdots$ & AB & ATLAS \\
2025pjx & 60849.549000 & $-6.121$ & $g$ & $>18.654$ & $\cdots$ & AB & ASAS-SN \\
2025pjx & 60855.500000 & $-0.170$ & orange & $>20.090$ & $\cdots$ & AB & ATLAS \\
2025pjx & 60855.597000 & $-0.073$ & $g$ & $>18.775$ & $\cdots$ & AB & ASAS-SN \\
\hline
\end{tabular*}
\tablefoot{All 1094 measurements (297 for SN~2025mvn, 448 for SN~2025ngs, and 349 for SN~2025pjx) will be available at the CDS. Phases are observer-frame days since explosion. Apparent magnitudes have no plotting offsets. UVW2, UVM2, UVW1, $U$, $B$, $V$, $R$, $I$, and $J$ use Vega; all other bands use AB. Upper limits ($>$) have no quoted error.}

\end{minipage}\par

\section{Spectroscopic observation log}
\label{app:spectroscopic_log}

\noindent\begin{minipage}{\columnwidth}
\captionsetup{type=table,skip=3pt}\centering
\scriptsize\setlength{\tabcolsep}{1.3pt}\renewcommand{\arraystretch}{0.94}

\caption{Log of the 46 spectra in Figs.~\ref{fig:spec_mvn}--\ref{fig:spec_pjx}.}
\label{tab:spectroscopic_log}
\begin{tabular*}{\columnwidth}{@{\extracolsep{\fill}}lrrlr@{}}
\hline\hline
UT date & MJD & Phase (d) & Telescope/Instrument & Range (\AA) \\
\hline

\multicolumn{5}{@{}l}{\textit{SN~2025mvn}}\\
2025-06-03 & 60829.536157 & $+1.40$ & Xinglong 2.16 m/BFOSC & 3812--8925 \\
2025-06-03 & 60829.881097 & $+1.74$ & NOT/ALFOSC & 3713--9685 \\
2025-06-03 & 60829.895381 & $+1.76$ & TNG/DOLORES & 3593--8069 \\
2025-06-04 & 60830.261366 & $+2.12$ & Gemini-N/GMOS & 3750--7720 \\
2025-06-04 & 60830.586829 & $+2.45$ & Xinglong 2.16 m/BFOSC & 3815--8926 \\
2025-06-04 & 60830.890685 & $+2.75$ & NOT/ALFOSC & 3712--9684 \\
2025-06-04 & 60830.976813 & $+2.84$ & LT/SPRAT & 4204--7893 \\
2025-06-05 & 60831.919308 & $+3.78$ & NOT/ALFOSC & 3711--9683 \\
2025-06-06 & 60832.529190 & $+4.39$ & Xinglong 2.16 m/BFOSC & 3812--8925 \\
2025-06-06 & 60832.912598 & $+4.77$ & NOT/ALFOSC & 3713--9685 \\
2025-06-07 & 60833.551053 & $+5.41$ & Xinglong 2.16 m/BFOSC & 3813--8926 \\
2025-06-09 & 60835.598912 & $+7.46$ & Xinglong 2.16 m/BFOSC & 3811--8925 \\
2025-06-11 & 60837.611296 & $+9.47$ & Xinglong 2.16 m/BFOSC & 3814--8926 \\
2025-06-11 & 60837.885346 & $+9.75$ & NOT/ALFOSC & 3712--9688 \\
2025-06-18 & 60844.029155 & $+15.89$ & GTC/OSIRIS & 3635--7784 \\
2025-06-22 & 60848.560498 & $+20.42$ & Xinglong 2.16 m/BFOSC & 3811--8900 \\
\hline
\multicolumn{5}{@{}l}{\textit{SN~2025ngs}}\\
2025-06-13 & 60839.324583 & $+2.02$ & Gemini-N/GMOS & 3720--7712 \\
2025-06-13 & 60839.411152 & $+2.11$ & UH88/SNIFS & 3401--9098 \\
2025-06-14 & 60840.960845 & $+3.66$ & GTC/OSIRIS & 3622--10296 \\
2025-06-16 & 60842.527662 & $+5.23$ & Xinglong 2.16 m/BFOSC & 3675--8504 \\
2025-06-17 & 60843.051401 & $+5.75$ & GTC/OSIRIS & 3636--7791 \\
2025-06-18 & 60844.052060 & $+6.75$ & GTC/OSIRIS & 4198--7556 \\
2025-06-20 & 60846.550810 & $+9.25$ & Xinglong 2.16 m/BFOSC & 3656--8353 \\
2025-06-25 & 60851.031794 & $+13.73$ & GTC/OSIRIS & 3636--7793 \\
2025-07-07 & 60863.911774 & $+26.61$ & LT/SPRAT & 4020--8086 \\
2025-07-25 & 60881.915366 & $+44.62$ & LT/SPRAT & 4020--8086 \\
2025-08-05 & 60892.926844 & $+55.63$ & LT/SPRAT & 4020--8086 \\
2025-08-11 & 60898.949476 & $+61.65$ & LT/SPRAT & 4140--8086 \\
2025-08-23 & 60910.945942 & $+73.65$ & LT/SPRAT & 4673--8086 \\
\hline
\multicolumn{5}{@{}l}{\textit{SN~2025pjx}}\\
2025-07-01 & 60857.190405 & $+1.52$ & GTC/OSIRIS & 3715--7777 \\
2025-07-02 & 60858.190405 & $+2.52$ & GTC/OSIRIS & 3715--7771 \\
2025-07-02 & 60858.545579 & $+2.88$ & UH88/SNIFS & 3401--9098 \\
2025-07-04 & 60860.154479 & $+4.48$ & GTC/OSIRIS & 3636--7792 \\
2025-07-05 & 60861.175475 & $+5.51$ & GTC/OSIRIS & 3637--7790 \\
2025-07-07 & 60863.199644 & $+7.53$ & LT/SPRAT & 4020--8086 \\
2025-07-08 & 60864.229607 & $+8.56$ & GTC/OSIRIS & 3636--7793 \\
2025-07-10 & 60866.150660 & $+10.48$ & GTC/OSIRIS & 3636--7788 \\
2025-07-24 & 60880.322060 & $+24.65$ & P60/SEDM & 3777--9223 \\
2025-07-26 & 60882.199936 & $+26.53$ & LT/SPRAT & 4020--8086 \\
2025-08-21 & 60908.037417 & $+52.37$ & LT/SPRAT & 4480--7902 \\
2025-09-13 & 60931.054994 & $+75.38$ & LT/SPRAT & 4618--7902 \\
2025-09-14 & 60932.730509 & $+77.06$ & Xinglong 2.16 m/BFOSC & 4481--8306 \\
2025-09-25 & 60943.094733 & $+87.42$ & LT/SPRAT & 4305--8086 \\
2025-09-28 & 60946.702662 & $+91.03$ & Xinglong 2.16 m/BFOSC & 3905--8884 \\
2025-10-23 & 60971.125371 & $+115.46$ & LT/SPRAT & 4195--8086 \\
2025-12-23 & 61032.261988 & $+176.59$ & Keck II/KCWI & 3578--5550, 5585--8921 \\
\hline
\end{tabular*}
\tablefoot{Phases since explosion and wavelength ranges are in the observer frame. For SN~2025ngs on 2025 June 18, the GTC MJD is the exposure-weighted midpoint of three 500-s exposures.}

\end{minipage}\par

\clearpage
\section{Hydrodynamical modelling procedure}
\label{app:hydro_methods}

Progenitors evolved with \textsc{mesa} \citep{HydroPaxton2011} are exploded with \textsc{SuperSNEC} \citep{HydroFremling2026}, the adaptive-grid implementation of \textsc{snec} \citep{HydroMorozova2015}. We vary $M_{\rm init}$, the Dutch wind scaling $\alpha_{\rm wind}$, and $E_{\rm exp}$ at fixed $Z=0.014$, using 1000 hydrodynamical zones. The $^{56}$Ni masses are fixed at $0.051$ and $0.0264\,M_\odot$ for SNe~2025pjx and 2025ngs, respectively, with mixing extending to a mass coordinate of $5\,M_\odot$. No CSM is included. The hydrogen-rich envelope mass is defined as $M_{\rm H,env}=M_{\rm final}-M_{\rm He,core}$, rather than the integrated hydrogen mass. We take $M_{\rm He,core}$ from the pre-supernova \textsc{mesa} models, where the helium-core boundary is defined by a hydrogen mass fraction of 0.01. We retain completed explosions of core-collapse RSG progenitors with $300\leq R_\star/R_\odot\leq1500$, $T_{\rm eff}\leq5000$~K, $M_{\rm H,env}\geq2\,M_\odot$, and total hydrogen mass $\geq1.5\,M_\odot$.

We fitted only the bolometric light curves, over 30--150~d for SN~2025pjx and 30--130~d for SN~2025ngs in the rest frame, using the redshifts and explosion epochs in Sect.~\ref{sec:sample} and Sect.~\ref{subsec:Photometric evolution}. The observed sample was held fixed, and each observation remained in its original 5-d bin when fitting the explosion-epoch offset.

The error bars in Fig.~\ref{fig:hydro_bolometric} include statistical and distance uncertainties but not the 0.06-dex floor used in the fit. To account for model uncertainties, we add 0.06~dex in quadrature to the statistical uncertainties in $\log L$. We interpolate each model at the individual observation times and average the residuals within each bin using inverse-variance weights. Bin uncertainties are weighted root-mean-square errors, without division by the square root of the number of measurements. A constant model luminosity offset has a zero-centred Gaussian prior with width 0.0605~dex for SN~2025pjx and 0.082~dex for SN~2025ngs, representing the adopted distance and extinction uncertainties. These correlated uncertainties are not added again to the point-by-point fitting errors. Explosion-epoch offsets have Gaussian penalties with observer-frame widths of 0.49~d for SN~2025pjx and 0.20~d for SN~2025ngs and are explored within $\pm3\sigma$. We exclude trial epochs whose analytically profiled luminosity offsets exceed $3\sigma$, and models with luminosity increases exceeding 0.12~dex over 10~d after day~70. We also exclude models with non-positive luminosities anywhere in the fitting window expanded by the allowed epoch offsets.

Both light-curve-based and joint luminosity--velocity fits have been used in previous studies \citep{HydroFang2025,HydroMartinez2020}. Here we adopt the luminosity-only score
\begin{equation}
\begin{split}
 S_L={}&8q_L+q_{\rm off}+P_{\rm smooth}+q_{t_{\rm exp}},
\end{split}
\label{eq:hydro_score}
\end{equation}
where $q_L$ is the mean squared uncertainty-normalised residual over the occupied bins, $q_{\rm off}$ and $q_{t_{\rm exp}}$ are the prior penalties, and $P_{\rm smooth}$ penalises late rebrightening above 0.04~dex. For each trial epoch, the luminosity offset is profiled analytically with the same $8/N$ residual weighting used in Eq.~\ref{eq:hydro_score}, where $N$ is the number of occupied bins; the epoch is then optimised over the allowed intervals of the piecewise-linear model interpolation. Thus both offsets minimise the same objective. The adopted weight defines a ranking statistic, not a calibrated $\chi^2$.

The minimum-score models have $(M_{\rm init}/M_\odot,\alpha_{\rm wind})=(11,2.7)$ for SN~2025pjx and $(13,3.0)$ for SN~2025ngs; these combinations do not uniquely determine the initial masses or evolutionary histories.

\newpage
\section{CMFGEN comparison procedure}
\label{app:cmfgen_method}
\label{sec:cmfgen_method}

We compared the spectra in the SN rest frame with the public \textsc{cmfgen} time series of \citet{Dessart2017A&A...605A..83D}, \citet{Dessart2023A&A...677A.105D}, and \citet{JacobsonGalan2024ApJ...970..189J}. We convolved each model with a Gaussian kernel matching the estimated instrumental resolution and divided the observed and model spectra by independently fitted, sigma-clipped cubic pseudo-continua. The score at each epoch is the mean of the root-mean-square residuals in windows covering H$\gamma$, N\,III/C\,III $\lambda4640$, He\,II $\lambda4686$, H$\beta$, He\,II $\lambda5411$, C\,IV $\lambda5801$, He\,I $\lambda5876$, and the H$\alpha$ core and wings. All windows have equal weight; the broad H$\alpha$ window also includes the core, so H$\alpha$ carries more weight than any single He, C, or N window. For SN~2025mvn we masked the narrow H$\alpha$ core in the NOT spectra because the two-dimensional frames show spatially offset host H\,II-region emission. The wings and other line windows were retained; low-signal-to-noise Xinglong/BFOSC spectra were excluded from the ranking.

For each observed spectrum, we searched model epochs within
$T=\max(0.75~{\rm d},\sigma_{t_0}+0.50~{\rm d})$ and selected the epoch
that minimised the phase-adjusted score
\begin{equation}
 S_{i,m}^{\rm phase}=S_{i,m}
 \left[1+0.15\left(\frac{\Delta t_{i,m}}{T}\right)^2\right],
\end{equation}
where $S_{i,m}$ is the mean feature-window residual and
$\Delta t_{i,m}$ is the rest-frame phase difference. Here $\sigma_{t_0}$
is the adopted observer-frame explosion-epoch uncertainty used to set
the heuristic matching tolerance $T$. For each model
family we then formed
\begin{equation}
 C_m=\left\langle S_{i,m}^{\rm phase}\right\rangle_i
 \left(1+0.45D_m\right),
\end{equation}
where $D_m=0$ if the model loses its electron-scattering wings within the observed transition interval; otherwise $D_m$ is the distance to the nearest interval boundary in units of the interval width. For SN~2025mvn, the Gemini-N and LT spectra at $+2.115$ and $+2.829$~d bracket the change in the wings. Including the explosion-epoch uncertainty gives 1.82--3.13~d for this scoring term only. The flash duration in Sect.~\ref{subsec:flash_timescale} is measured separately from He\,II $\lambda4686$.

We ranked models by increasing $C_m$, treating those within 20\% of the minimum as neighbouring solutions. Unlike the comparison of \citet{JacobsonGalan2024ApJ...970..189J}, this score does not use peak magnitudes or rise times. As an external check, it recovered r1w5r/r1w5h for SN~2013fs and the r1w6 family for SN~2023ixf \citep{Yaron2017NatPh..13..510Y,Dessart2017A&A...605A..83D,Bostroem2023ApJ...956L...5B,JacobsonGalan2023ApJ...954L..42J}, though the preferred variant within the latter family differed from that of \citet{JacobsonGalan2023ApJ...954L..42J}.

To test sensitivity to the broad blue emission discussed in Sect.~\ref{sec:cmfgen_comparison} \citep[see also][]{Quimby2007ApJ...666.1093Q,Dessart2008ApJ...675..644D,Hosseinzadeh2022ApJ...935...31H,Pearson2023ApJ...945..107P,Andrews2024ApJ...965...85A}, we added a 4385--4585~\AA\ window. The two highest-ranked families remained unchanged for both SN~2025mvn and SN~2025ngs.

\end{appendix}
\end{document}